\documentclass[twocolumn]{aa}

\usepackage{graphicx}
\usepackage{xcolor}
\usepackage{longtable}
\usepackage{txfonts}
\usepackage{pdflscape}
\usepackage{lipsum}
\usepackage{subcaption}
\usepackage{lscape}
\usepackage{placeins}
\usepackage{natbib,twoopt}   
\bibpunct{(}{)}{;}{a}{}{,}
\usepackage[colorlinks, citecolor={blue}]{hyperref}

\begin{document}

   \title{A circular polarization search for radio-emitting G/K/M-type stars within 100 pc with the ASKAP EMU survey}

   \author{Shouzhi Wang\inst{1,2}\fnmsep\thanks{szwang@bao.ac.cn} \and Biwei Jiang\inst{1, 2}\fnmsep\thanks{bjiang@bnu.edu.cn} \and Qichen Huang\inst{3} \and Shaoteng Huang\inst{1,2} \and Jundan Nie\inst{4}}

   \institute{Institute for Frontiers in Astronomy and Astrophysics, Beijing Normal University, Beijing 102206, People's Republic of China \email{szwang@bao.ac.cn, bjiang@bnu.edu.cn}
   \and School of Physics and Astronomy, Beijing Normal University, Beijing 100875, People's Republic of China
   \and School of Physics, The University of Sydney, Camperdown
   NSW 2050, Commonwealth of Australia
   \and National Astronomical Observatories, Chinese Academy of Sciences, Beijing 100101, People's Republic of China}

   \date{}

  \abstract 
   {Circularly polarized radio emission provides a sensitive probe of highly magnetized and potentially coherent radio processes in late-type stars. However, systematic samples of nearby G/K/M-type stars selected from sensitive wide-field Stokes \(V\) radio surveys remain limited.}
   {We aim to construct a reliable sample of nearby circularly polarized radio-emitting G/K/M-type candidates from the ASKAP EMU survey and investigate their radio--X-ray properties, possible emission mechanisms, and dependence on stellar parameters and rotation.}
   {We conducted a blind search for radio sources in 549 available EMU Stokes \(V\) continuum images and cross-matched the resulting detections with the official EMU Selavy Stokes \(I\) component catalogs within \(2^{\prime\prime}\). We subsequently cross-matched the radio sources with the Gaia Catalog of Nearby Stars and applied Gaia color--absolute-magnitude criteria to select G/K/M-type stellar candidates within \(100~{\rm pc}\). We then combined the radio measurements with Gaia-derived stellar parameters, eROSITA X-ray constraints, and TARS rotation measurements. We compared these sources with the G\"udel--Benz relation, investigated the correlations of radio activity with stellar parameters and rotation, and examined the dependence of the Stokes \(V\) detection rate on stellar rotation.}
   {We identified 90 circularly polarized radio-emitting G/K/M-type stellar candidates with Gaia optical counterparts, comprising 2 G-type, 16 K-type, and 72 M-type candidates. These sources are systematically radio-overluminous relative to the classical G\"udel--Benz relation. The radio luminosity \(L_{\nu,{\rm R}}\) is positively correlated with stellar mass. Among the 66 sources with rotation measurements, \(L_{\nu,{\rm R}}\) shows no statistically significant correlation with either rotation period or Rossby number. After normalization by bolometric luminosity, however, \(L_{\nu,{\rm R}}/L_{\rm bol}\) increases significantly toward lower Rossby numbers, while its correlation with rotation period remains statistically insignificant. Rapidly rotating stars also have a significantly higher probability of being detected in Stokes \(V\), and this dependence remains significant after accounting for stellar mass and distance.}
   {}

   \authorrunning{Wang et al. }        
   \titlerunning{Circularly polarized radio G/K/M-type stars}          
   \maketitle
   \nolinenumbers

\section{Introduction}
\label{sec:introduction}

Magnetic activity is a fundamental property of late-type stars and is ultimately linked to the coupling between convection, rotation, and magnetic-field generation. G-, K-, and M-type stars span a wide range of stellar masses, internal structures, and convective properties, from solar-type stars with radiative cores and convective envelopes to lower-mass M dwarfs that become fully convective \citep{2024ARA&A..62..593H}. These stars therefore provide a useful laboratory for studying how magnetic activity changes with stellar mass and rotation. M dwarfs are of particular interest because they are the most numerous stellar population in the Galaxy \citep{2010AJ....139.2679B} and can remain magnetically active over long timescales and across a wide range of rotation rates \citep[e.g.][]{2011ApJ...743...48W,2018MNRAS.479.2351W,2021A&ARv..29....1K, 2022A&A...662A..41R}. Magnetic activity produces observable signatures across multiple wavelength bands. Optical activity indicators and X-ray emission mainly trace chromospheric and coronal heating, whereas radio emission is particularly sensitive to non-thermal electrons, magnetic-field geometry, and magnetospheric plasma processes \citep{1985ARA&A..23..169D}.

Radio emission from cool stars can arise from both incoherent and coherent mechanisms, which differ in their brightness temperatures, circular polarization fractions, and temporal--spectral behavior \citep{1980SSRv...26....3M,1985ARA&A..23..169D}. Incoherent gyrosynchrotron radiation is produced by mildly relativistic electrons spiraling in stellar magnetic fields and is commonly associated with flares and coronal magnetic activity. In contrast, coherent plasma emission is produced when energetic electron beams excite Langmuir waves that are subsequently converted into escaping electromagnetic radiation, whereas electron cyclotron maser (ECM) emission is driven by unstable anisotropic electron distributions in magnetized plasma \citep{1985ARA&A..23..169D,2006A&ARv..13..229T}. These coherent processes can produce very high brightness temperatures, large circular polarization fractions, and emission that is structured in time and frequency or modulated by stellar rotation \citep[e.g.][]{2006ApJ...653..690H,2007ApJ...663L..25H,2008ApJ...684..644H,2019ApJ...871..214V,2025Natur.647..603C, 2026ApJ..1003L..48W}. Distinguishing between these mechanisms is essential for assessing whether the observed radio emission traces coronal magnetic activity or instead arises from large-scale magnetospheric or auroral-like processes, and for constraining the magnetic fields in the emitting regions.

A classical reference for stellar radio activity is the Güdel--Benz relation, which links radio and X-ray luminosities in many magnetically active stars \citep{1993ApJ...405L..63G,1994A&A...285..621B}. This relation is usually interpreted as evidence for a connection between non-thermal electrons and hot coronal plasma \citep{2002ARA&A..40..217G}. However, this relation does not appear to apply universally to radio-emitting late-type stars. The clearest examples come from recent low-frequency studies of nearby M dwarfs. LOFAR observations have revealed a population of nearby M dwarfs with coherent, highly circularly polarized radio emission, including systems whose radio luminosities are not simply predicted by traditional chromospheric or coronal activity indicators \citep{2021NatAs...5.1233C}. Follow-up analyses using TESS light curves showed that the LOFAR-detected M dwarfs include both frequently flaring, activity-driven sources and low-activity auroral-like candidates whose radio emission is difficult to explain by ordinary stellar flaring alone \citep{2021ApJ...919L..10P}. In the radio--X-ray plane, such radio-emitting M dwarf candidates can occupy radio-overluminous regions relative to the classical Güdel--Benz relation. These results suggest that, for at least some low-mass stars, radio emission can be strongly enhanced relative to the coronal X-ray output, and that coherent or magnetospheric radio emission may be partly decoupled from ordinary coronal heating.

These findings have motivated broader searches for radio-emitting stars across different observing frequencies and survey depths. Circular polarization provides a particularly useful selection criterion for wide-field radio surveys. Strong Stokes \(V\) emission is uncommon among the dominant background extragalactic radio source population, but often points to coherent, highly beamed, or strongly magnetized stellar radio emission. For example, V-LoTSS has identified a diverse population of circularly polarized radio sources \citep{2023A&A...670A.124C}. By cross-matching LoTSS, V-LoTSS, and VLASS sources with the GCNS, \citet{2024A&A...684A...3Y} showed that the radio-detected nearby stellar
population is dominated by chromospherically active stellar systems and M dwarfs. They also found that radio detectability changes across the M dwarf sequence, with a transition near spectral type M4 that may be related to the onset of full convection and a shift toward large-scale magnetospheric particle acceleration. At GHz frequencies, \citet{2021MNRAS.502.5438P} used the Rapid ASKAP Continuum Survey (RACS) to search for radio sources with significant Stokes \(V\) emission and identified circularly polarized radio stars ranging from M dwarfs to magnetic chemically peculiar A- and B-type stars, demonstrating the effectiveness of this approach for selecting Galactic stellar radio emitters.

The Evolutionary Map of the Universe (EMU) survey with ASKAP offers a powerful data set for extending such searches \citep{2021PASA...38...46N}. EMU observes at a central frequency of \(944~{\rm MHz}\) with a bandwidth of \(288~{\rm MHz}\), and provides sensitive wide-field continuum imaging, including Stokes \(V\) images. These data enable systematic searches for circularly polarized radio sources over a large sky area. At the same time, the Gaia Catalog of Nearby Stars (GCNS) offers a clean reference sample of candidate nearby objects within 100 pc \citep{2021A&A...649A...6G}, allowing radio detections to be associated with nearby stellar counterparts with reliable distances and optical photometry. Combining EMU with GCNS therefore provides the basis for constructing a nearby sample of circularly polarized radio G/K/M-type candidates and for studying their radio properties in the context of stellar parameters, X-ray emission, and rotation.

In this work, we combine the EMU Stokes \(I\) component catalogs, the corresponding Stokes \(V\) continuum images, and the GCNS to construct a sample of circularly polarized radio-emitting G/K/M-type stellar candidates within \(100~{\rm pc}\). We combine the EMU measurements with Gaia-based stellar parameters, eROSITA X-ray constraints, and TARS rotation measurements to investigate the multiwavelength properties of these nearby stellar candidates. We examine their locations relative to the classical G\"udel--Benz relation, discuss possible radio emission mechanisms using their observed circular polarization properties, and investigate the dependence of radio luminosity on stellar mass and rotation. We then further examine whether the Stokes \(V\) detection rate depends on stellar rotation. Finally, we combine the GCNS and SIMBAD cross-matching results to investigate the likely counterparts and population composition of the full circularly polarized radio-source sample.

The paper is organized as follows. Section~\ref{sec:obs_sample} describes the EMU radio data, the Stokes \(V\)-based source selection, the reliability tests, and the Gaia-based construction of the nearby G/K/M-type candidate sample. Section~\ref{sec:results_discussion} presents the radio--X-ray comparison, constraints on the possible radio emission mechanisms, trends with stellar parameters and rotation, the Stokes \(V\) detection-rate analysis, and the counterpart analysis of the full circularly polarized radio-source sample. Section~\ref{sec:summary} summarizes the main results.

\section{Observations and sample selection}
\label{sec:obs_sample}

\subsection{ASKAP EMU radio data}
\label{subsec:emu_data}

The radio data used in this work are based on observations from the EMU radio continuum survey \citep{2021PASA...38...46N} conducted with ASKAP. ASKAP is a wide-field radio interferometer located in Western Australia and uses phased-array feed (PAF) technology to form 36 simultaneous beams, enabling efficient continuum imaging over large areas of the sky \citep{2009IEEEP..97.1507D, 2021PASA...38....9H}. A typical EMU field covers an area of \(\sim36~{\rm deg^2}\) and is observed for about 10 hr, reaching a sensitivity of order \(\sim30~\mu{\rm Jy~beam^{-1}}\) with an angular resolution of \(\sim15^{\prime\prime}\). This provides sufficient sensitivity to detect compact radio sources at sub-mJy flux densities. The EMU observations cover a frequency range of 800--1088 MHz, with a spectral resolution of 1 MHz and a time resolution of 10 s. 

As of 2026 May 12, 549 EMU observations from Project AS201 were publicly available, all of which were included in this study. After accounting for repeated pointings and overlaps between adjacent images, the available data cover a total sky area of \(11\,046~{\rm deg^2}\). The sky distribution of these observations is shown in Fig.~\ref{figa1}. Approximately \(83.4\%\) of the covered area lies at high Galactic latitudes (\(|b|>10^\circ\)), while the remaining \(16.6\%\) lies at \(|b|\leq10^\circ\).

Importantly, the availability of Stokes \(V\) continuum images allows us to use circular polarization as an additional selection criterion. Observationally, most background extragalactic radio sources are only weakly circularly polarized, because their centimeter-wavelength emission is generally dominated by incoherent synchrotron radiation from large, optically thin emitting regions. In such regions, magnetic field disorder, the superposition of multiple emitting components, and propagation effects dilute the net circular polarization. Image-based circular polarization surveys have shown that sources with circular polarization fractions above a few per cent constitute only a very small fraction of the radio source population \citep[e.g.][]{2018MNRAS.478.2835L,2021MNRAS.502.5438P,2023A&A...670A.124C}. Stokes \(V\)-based selection therefore helps reduce contamination from the background population and identify promising nearby stellar radio emitters.

We performed a blind source search on all available EMU Stokes \(V\) images. Local background and rms maps were generated for each image using the Background And Noise Estimator (BANE), and source extraction was performed using the Aegean source finder \citep{2012MNRAS.422.1812H,2018PASA...35...11H}. Aegean was run with a \(5\sigma\) seed threshold and a \(4\sigma\) flood threshold. The blind search yielded a total of \(136\,927\) positive and negative Stokes \(V\) components. Because the Aegean seed threshold is applied to image pixels during source detection rather than to the final fitted component measurements, we then explicitly required \(|S_{{\rm peak},V}|/{\sigma_V}\geq5,\) where \(S_{{\rm peak},V}\) is the fitted peak Stokes \(V\) flux density and \(\sigma_V\) is the local rms noise estimated by BANE. This criterion ensures that every retained component has a measured peak signal-to-noise ratio of at least 5. After applying this criterion, \(132\,849\) Stokes \(V\) components remained.

For the corresponding Stokes \(I\) measurements, we used the official EMU Selavy component catalogs\footnote{\url{https://data.csiro.au/collection/csiro:57193?q=EMU&_st=keyword&_str=80&_si=5}}. The 549 EMU observations included in this study contained a total of \(11\,769\,657\) Stokes \(I\) components. We then applied the following selection criteria to these components: \(S_{{\rm peak},I}/\sigma_I\geq5\) and \(S_{{\rm int},I}/S_{{\rm peak},I}<1.5\). Here, \(S_{{\rm peak},I}\) and \(S_{{\rm int},I}\) are the peak and integrated Stokes \(I\) flux densities, respectively, and \(\sigma_I\) is the local image rms noise reported in the Selavy catalogs. The first criterion requires a Stokes \(I\) detection significance of at least \(5\sigma\), while the integrated-to-peak flux-density criterion reduces contamination from clearly extended or blended radio components and preferentially retains unresolved or marginally resolved compact sources. After additionally removing components with invalid flux-density or rms-noise measurements, \(9\,767\,450\) components remained in the final quality-controlled Stokes \(I\) catalog.

We then cross-matched the Stokes \(V\) and Stokes \(I\) component catalogs separately for each EMU observation, adopting \(2^{\prime\prime}\) as the maximum allowed angular separation for the Stokes \(I\)--\(V\) cross-match. This relatively strict matching radius reduces the probability of spurious positional associations caused by sidelobe components and polarization-leakage structures near bright Stokes \(I\) sources. The cross-match yielded \(22\,050\) Stokes \(I\)--\(V\) associations within \(2^{\prime\prime}\). To quantify contamination arising from chance positional coincidences, we applied positional shifts with random directions and magnitudes of \(5^{\prime}\)--\(20^{\prime}\) to the Stokes \(V\) components within each EMU observation and repeated the cross-match for 50 independent trials. Within the \(2^{\prime\prime}\) matching radius, the mean number of false matches per trial was 39.20, with a trial-to-trial standard deviation of 6.09. This corresponds to an expected contamination fraction of approximately \(0.18\%\), or an empirical matching reliability of approximately \(99.82\%\).

\begin{figure*}
\centering
\includegraphics[width=\textwidth]{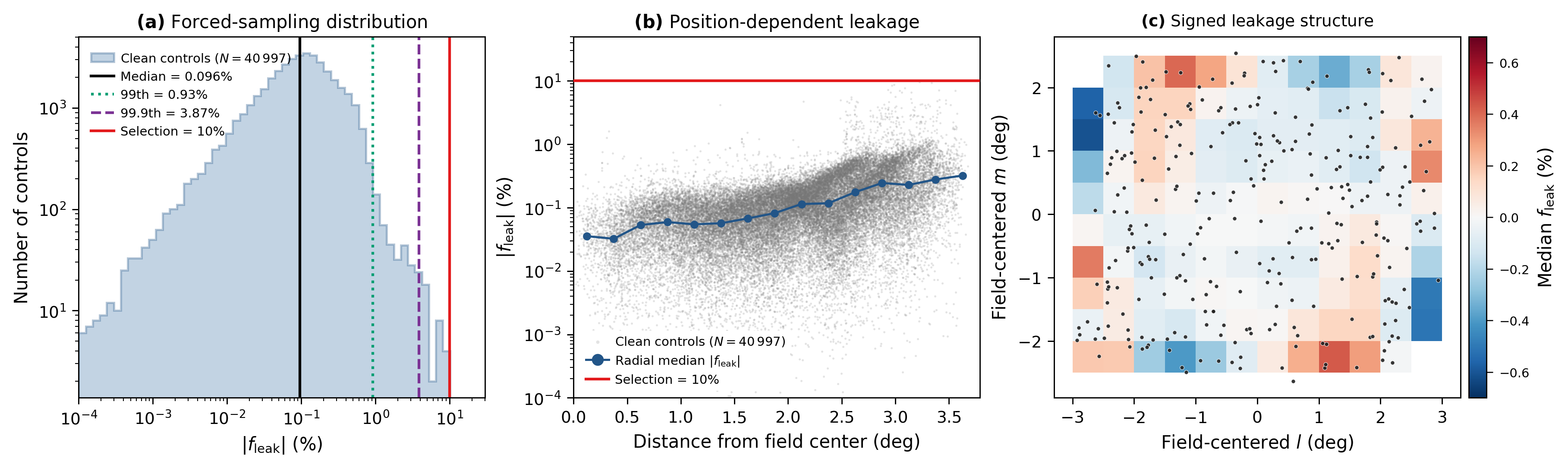}
\caption{Instrumental leakage from Stokes \(I\) into Stokes \(V\). Panel~(a) shows the distribution of the absolute fractional leakage, \(\lvert f_{\rm leak}\rvert\). The vertical lines mark the median, the 99th and 99.9th percentiles, and the adopted \(10\%\) circular-polarization selection threshold, as indicated in the legend. Panel~(b) shows the individual \(\lvert f_{\rm leak}\rvert\) measurements as a function of distance from the field center; the blue curve gives the median calculated in radial bins of width \(0.25^\circ\), and the red solid line marks the \(10\%\) threshold. Panel~(c) shows the median signed \(f_{\rm leak}\) in \(0.5^\circ\times0.5^\circ\) field-centered cells. Black points indicate the field-centered positions of the 307 independent circularly polarized radio sources in our sample.} 
\label{fig:leakage}
\end{figure*}

To quantify instrumental leakage from Stokes \(I\) into Stokes \(V\), we constructed a control sample of bright, compact, and isolated Stokes \(I\) components, broadly following the approach adopted in previous ASKAP polarization assessments \citep[e.g.][]{2021MNRAS.502.5438P,2026PASA...43...92D}. We required \(S_{{\rm peak},I}/\sigma_I\geq1\,000\) to ensure robust Stokes \(I\) peak-flux-density measurements and sufficient source brightness for characterizing low-level fractional leakage. We further required \(S_{{\rm int},I}/S_{{\rm peak},I}<1.5\) to exclude substantially resolved components, because extended structure can make the Stokes \(I\) peak flux density less directly comparable to the Stokes \(V\) pixel value sampled at the corresponding position and thereby bias the inferred leakage fraction. We also excluded sources with an additional Stokes \(I\) component within \(30^{\prime\prime}\) to minimize contamination from source blending and imaging artifacts associated with neighboring sources. At the position of each retained control component, we sampled the Stokes \(V\) image and the corresponding BANE background map. We calculated the fractional leakage as \(f_{\rm leak}=(V_{\rm samp}-V_{\rm bkg})/S_{{\rm peak},I}\), where \(V_{\rm samp}\) is the Stokes \(V\) pixel value at the position of the Stokes \(I\) source and \(V_{\rm bkg}\) is the local Stokes \(V\) background estimated by BANE. The resulting control sample contained \(40\,997\) measurements. As shown in Fig.~\ref{fig:leakage}, the median \(\lvert f_{\rm leak}\rvert\) was \(0.096\%\), while the 99th and 99.9th percentiles were \(0.93\%\) and \(3.87\%\), respectively. To examine the spatial variation in leakage, we grouped the measurements into radial bins of width \(0.25^\circ\) and \(0.5^\circ\times0.5^\circ\) cells in field-centered coordinates, retaining only radial bins and cells containing at least \(100\) measurements. Although the median \(\lvert f_{\rm leak}\rvert\) increased toward the field edge, the maximum radial-bin median was \(0.32\%\), while the largest absolute value of the median signed fractional leakage among the two-dimensional cells was \(0.61\%\). In addition, approximately parallel structures appear on the right-hand side of the scatter distribution in panel~(b) of Fig.~\ref{fig:leakage}. These may reflect the projection of an azimuthally varying two-dimensional residual leakage pattern onto radial distance. Such a pattern could be associated with the spatially varying polarization response of the ASKAP beams and their weighting during mosaicking. None of the \(40\,997\) control measurements exhibited \(\lvert f_{\rm leak}\rvert\geq10\%\). To estimate the possible contribution of the leakage tail beyond this threshold, we fitted a power-law model to the control measurements with \(2\%\leq\lvert f_{\rm leak}\rvert<10\%\). Assuming that the fitted power law continues above 10\%, the extrapolated expected number of measurements exceeding the threshold is 11.5, corresponding to approximately \(0.028\%\) of all control measurements. If caused by instrumental leakage, these exceedances could be misidentified during selection as sources with intrinsic circular polarization, although their expected number is small relative to the control sample.

Based on the polarization-leakage assessment, and considering previous findings that sources with fractional circular polarization above \(10\%\) are rare among background extragalactic radio sources and are more commonly associated with stellar systems, ultracool dwarfs, or pulsars \citep[e.g.][]{1998MNRAS.301..235G,1998MNRAS.300..373H,2019ApJ...871..214V,2021MNRAS.502.5438P}, we adopted \(\lvert V\rvert/I\geq10\%\) as the circular-polarization selection criterion, where
\(\lvert V\rvert/I= {\lvert S_{{\rm peak},V}\rvert}/{S_{{\rm peak},I}}.
\) Applying this criterion to the \(22\,050\) reliable Stokes \(I\)--\(V\) matches yielded \(363\) candidates. We subsequently inspected the corresponding Stokes \(I\) and \(V\) images and rejected \(10\) spurious detections associated with residual sidelobe artifacts near bright sources, leaving \(353\) reliable circularly polarized detections. Because some sky regions were covered by overlapping or repeated EMU observations, detections separated by no more than \(5^{\prime\prime}\) were grouped as repeated detections of the same radio source. After visually verifying these associations, we obtained a final sample of \(307\) unique Stokes \(V\) radio sources. We then overplotted their field-centered positions on the two-dimensional leakage map shown in panel~(c) of Fig.~\ref{fig:leakage}. The figure shows that these sources are distributed across the field, with no obvious concentration toward the field edges. These sources form the parent radio sample for the subsequent Gaia cross-match and nearby G/K/M-type star selection.

\subsection{Gaia cross-match and CMD-based G/K/M-type star selection}
\label{subsec:gaia_selection}

We restrict the analysis to sources within 100 pc. This local-volume cut helps ensure reliable Gaia astrometry and photometry, reduces the probability of chance associations between radio sources and unrelated optical counterparts, and selects sources for which the impact of interstellar extinction is expected to be negligible. To identify nearby stellar counterparts to the radio sample, we cross-matched the radio catalogs with GCNS \citep{2021A&A...649A...6G}. The GCNS is based on Gaia EDR3 and uses a probabilistic selection to provide a clean and well-characterized catalog of candidate nearby objects within 100 pc. The published GCNS contains \(331\,312\) sources.

The GCNS includes sources with parallaxes as low as \(\varpi\simeq8\) mas in order to account for uncertainties near the 100 pc boundary. For the present work, we further restricted the GCNS parent sample to \(\varpi>10\) mas, corresponding to \(d<100\) pc. We also required a parallax signal-to-noise ratio of \(\varpi/\sigma_\varpi>10\) and \({\tt visibility\_periods\_used}>8\), yielding \(300\,814\) nearby sources with reliable astrometry. We did not impose a \({\tt RUWE}\) cut, in order to avoid excluding unresolved binary or multiple systems from the sample. To ensure reliable photometry, we further required the Gaia \(G\) and \(G_{\rm RP}\) band photometric flux signal-to-noise ratios to be greater than 10. After this photometric quality cut, \(294\,253\) sources remained for the subsequent CMD-based G/K/M-type star selection.

When cross-matching the 307 unique radio sources with the quality-controlled GCNS catalog, we accounted for the non-negligible proper motions of nearby stars. For each radio source, we first searched for Gaia candidate counterparts within a radius of \(2.5^{\prime}\). This initial search radius was chosen based on the distribution of expected proper-motion displacements for GCNS sources between the Gaia reference epoch J2016.0 and the ASKAP observing epochs, ensuring that high-proper-motion nearby stars were not missed before epoch propagation. The Gaia positions of these candidates at epoch J2016.0 were then propagated to the corresponding ASKAP observing epoch using their proper motions. After this proper-motion correction, we adopted a conservative final matching radius of \(2^{\prime\prime}\), motivated by the positional uncertainty distribution reported for the EMU data by \citet{2021PASA...38...46N}. The cross-match yielded 110 radio sources with at least one Gaia candidate counterpart within \(2^{\prime\prime}\). Of these, 107 had a unique counterpart, while the remaining three radio sources each had two possible Gaia counterparts. Because the available EMU positions did not allow us to determine which stellar component was responsible for the radio emission in these three systems, we classified these associations as ambiguous and excluded them from the subsequent CMD analysis.

To quantify contamination from chance positional associations between the radio and Gaia sources, we applied positional shifts with random directions and magnitudes of \(60^{\prime\prime}\)--\(180^{\prime\prime}\) to the radio sources and repeated the proper-motion-corrected cross-match \(1\,000\) times. Within the adopted \(2^{\prime\prime}\) matching radius, the mean number of unique false matches per trial was 0.006, with a trial-to-trial standard deviation of 0.077. Relative to the 107 reliable matches, this corresponds to an expected contamination fraction of 0.006\%, or an empirical matching reliability of 99.994\%. These results indicate that contamination from chance positional associations is negligible for the adopted matching procedure.

\begin{figure}
\centering
\includegraphics[width=0.5\textwidth]{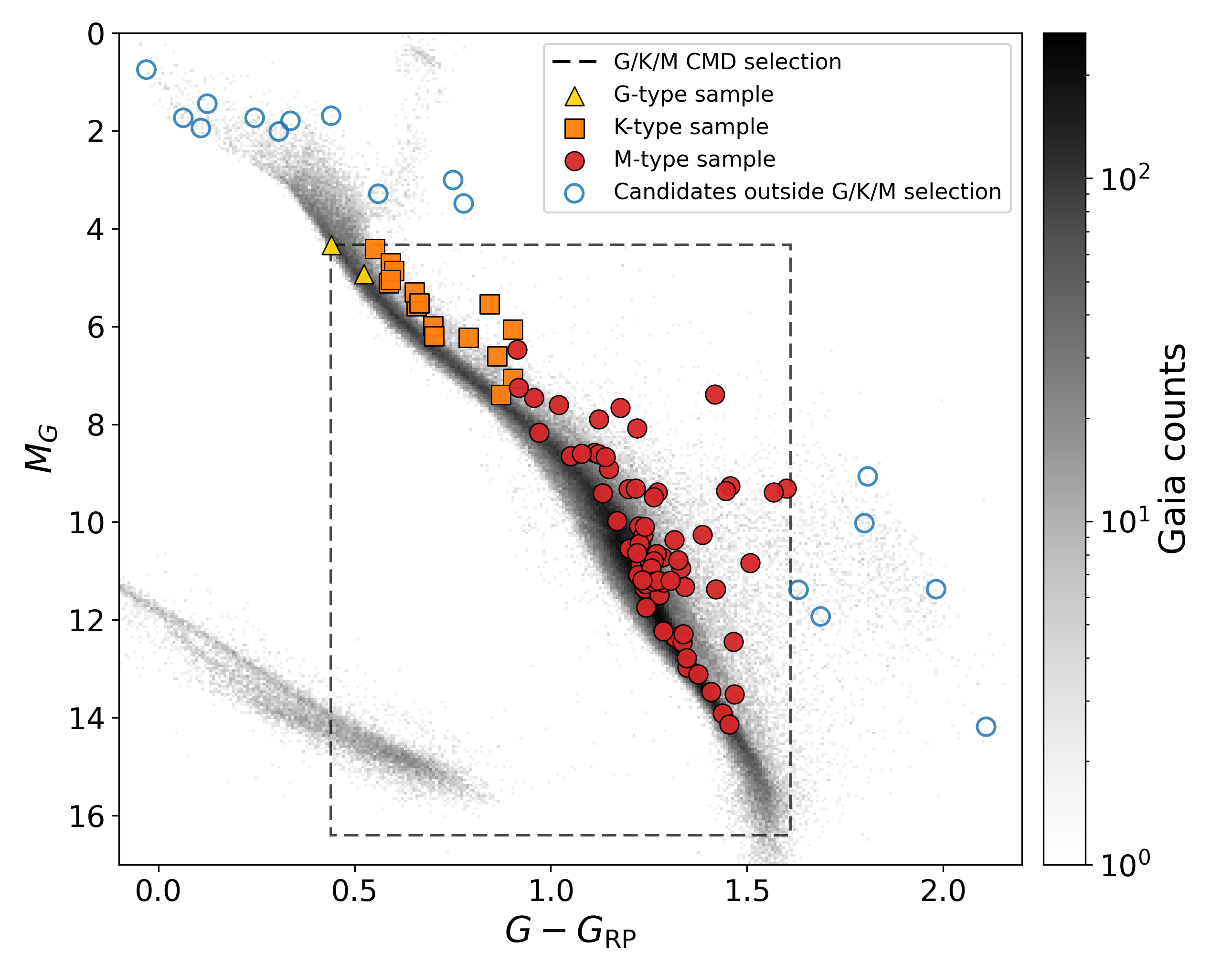}
\caption{Gaia color--magnitude diagram used for the G/K/M-type star selection. The gray-scale background shows the density distribution of the \(294\,253\) GCNS sources retained after applying additional astrometric and photometric quality cuts, requiring \(\varpi>10\) mas, \(\varpi/\sigma_\varpi>10\), \({\tt visibility\_periods\_used}>8\), and signal-to-noise ratios greater than 10 in both the Gaia \(G\) and \(G_{\rm RP}\) bands. The color bar indicates the logarithmically scaled GCNS source counts. The dashed rectangle marks the adopted selection region, defined by \(0.439<G-G_{\rm RP}<1.610\) and \(4.325<M_G<16.400\), approximately corresponding to spectral types G0--M9.5 based on the empirical sequence of \citet{2013ApJS..208....9P}. Open blue circles represent radio sources that fall outside the selection region. Filled symbols show the selected circularly polarized radio G/K/M-type star candidates, with yellow triangles, orange squares, and red circles denoting G-type, K-type, and M-type candidates, respectively.}

\label{fig1}
\end{figure}

For each of the 107 matched GCNS sources, we calculated the Gaia absolute \(G\) band magnitude as \(M_G = G + 5\log_{10}(\varpi_{\rm mas}) - 10\), where \(\varpi_{\rm mas}\) is the Gaia parallax in milliarcseconds. We then selected G/K/M-type star candidates in the Gaia color--magnitude diagram (CMD) using \(G-G_{\rm RP}\) and \(M_G\). The adopted CMD selection is \(0.439 < G-G_{\rm RP} < 1.61\) and \(4.325 < M_G < 16.40\). These limits are guided by the empirical main-sequence colors and absolute magnitudes tabulated by \citet{2013ApJS..208....9P}\footnote{\url{https://www.pas.rochester.edu/~emamajek/EEM_dwarf_UBVIJHK_colors_Teff.txt}}, approximately corresponding to spectral types G0--M9.5. This selection yielded a final sample of 90 circularly polarized radio G/K/M-type star candidates, comprising 2 G-type, 16 K-type, and 72 M-type candidates (see Table~\ref{tab1}, Fig.~\ref{fig1}, and Fig.~\ref{figa1}).

\begin{table*}
\caption{Properties of the EMU circularly polarized G/K/M-type candidate sample.}
\label{tab1}
\centering
\resizebox{\linewidth}{!}{
\begin{tabular}{lccccccccccccccccc}
\hline\hline
ASKAP name & Gaia DR3 & RA$_{I}$ (J2000) & Dec$_{I}$ (J2000) & RA$_{V}$ (J2000) & Dec$_{V}$ (J2000) & $d$ & $M_\star$ & $R_\star$ & $T_{\rm eff}$ & SpT & $S_{{\rm peak},I}$ & $S_{{\rm peak},V}$ & $V/I$ & $\log L_{\nu,{\rm R}}$ & $\log L_{\rm X}$ & $P_{\rm rot}$ & $Ro$ \\
 & &  &  &  &  & (pc) & ($M_\odot$) & ($R_\odot$) & (K) & & (mJy beam$^{-1}$)&(mJy beam$^{-1}$) & (\%) & (erg s$^{-1}$ Hz$^{-1}$) & (erg s$^{-1}$) & (d) & \\
\hline
J001650-071015 & 2431240115634106112 & 00:16:50.06 & -07:10:14.7 & 00:16:50.14 & -07:10:14.1 & 71.38 & 0.55 & 0.56 & 3791 & M0.5 & $0.93\pm0.06$ & $-0.22\pm0.04$ & $-23.3\pm4.7$ & 15.75 & -- & 0.308 & 0.008 \\
J003303-631746 & 4900721791142464384 & 00:33:03.44 & -63:17:46.8 & 00:33:03.47 & -63:17:47.6 & 38.87 & 0.25 & 0.28 & 3233 & M4 & $0.56\pm0.04$ & $0.41\pm0.02$ & $73.0\pm6.8$ & 15.00 & 28.71 & 2.081 & 0.022 \\
J012242-291114 & 5029355443182094336 & 01:22:42.64 & -29:11:15.0 & 01:22:42.53 & -29:11:14.2 & 83.68 & 0.23 & 0.27 & 3211 & M4 & $0.19\pm0.03$ & $-0.12\pm0.02$ & $-62.2\pm13.9$ & 15.20 & 28.55 & -- & -- \\
J012758-603224 & 4716574999607065088 & 01:27:58.94 & -60:32:24.1 & 01:27:58.97 & -60:32:24.3 & 50.45 & 0.18 & 0.22 & 3106 & M4.5 & $0.77\pm0.03$ & $-0.70\pm0.02$ & $-91.1\pm4.3$ & 15.37 & 28.53 & 0.340 & 0.003 \\
J020535-110521 & 2461381710785310080 & 02:05:35.79 & -11:05:21.5 & 02:05:35.71 & -11:05:22.2 & 95.36 & 0.24 & 0.28 & 3228 & M4 & $0.30\pm0.06$ & $-0.28\pm0.03$ & $-92.4\pm19.8$ & 15.51 & -- & -- & -- \\
J021727-592254 & 4714117865996976768 & 02:17:27.55 & -59:22:54.5 & 02:17:27.61 & -59:22:54.5 & 14.67 & 0.15 & 0.18 & 3015 & M5 & $0.98\pm0.03$ & $0.53\pm0.02$ & $53.9\pm2.6$ & 14.40 & 28.03 & 5.238 & 0.040 \\
J023948-425305 & 4946915641880235904 & 02:39:48.54 & -42:53:05.5 & 02:39:48.46 & -42:53:04.1 & 39.51 & 0.19 & 0.23 & 3130 & M4.5 & $0.90\pm0.03$ & $0.14\pm0.02$ & $15.7\pm2.1$ & 15.23 & 29.87 & -- & -- \\
J024147-525930 & 4742040513540707072 & 02:41:47.48 & -52:59:30.6 & 02:41:47.46 & -52:59:31.5 & 43.34 & 0.38 & 0.38 & 3440 & M3 & $0.35\pm0.03$ & $0.28\pm0.02$ & $80.9\pm10.4$ & 14.89 & 30.04 & 0.519 & 0.008 \\
J033647-554502 & 4730672387943135616 & 03:36:47.53 & -55:45:02.4 & 03:36:47.39 & -55:45:02.4 & 29.56 & 0.24 & 0.28 & 3223 & M4 & $0.80\pm0.03$ & $0.56\pm0.02$ & $70.2\pm4.2$ & 14.92 & 28.76 & 3.085 & 0.032 \\
J040003-290216 & 4888246251178417024 & 04:00:03.87 & -29:02:16.7 & 04:00:03.85 & -29:02:16.7 & 50.58 & 0.69 & 0.67 & 4299 & K6 & $0.92\pm0.04$ & $-0.34\pm0.02$ & $-36.5\pm2.9$ & 15.45 & 30.17 & 4.551 & 0.164 \\
J040711-291834 & 4888739652724339712 & 04:07:11.41 & -29:18:34.4 & 04:07:11.42 & -29:18:33.1 & 75.86 & 0.11 & 0.14 & 2838 & M6 & $0.35\pm0.03$ & $-0.20\pm0.02$ & $-56.2\pm7.1$ & 15.38 & 29.90 & -- & -- \\
J040729-523422 & 4780401443441735168 & 04:07:29.49 & -52:34:23.0 & 04:07:29.32 & -52:34:22.1 & 33.65 & 0.78 & 0.76 & 4844 & K3 & $1.45\pm0.03$ & $-0.16\pm0.02$ & $-11.1\pm1.3$ & 15.29 & 29.93  & 2.561 & 0.115 \\
J041517-074049 & 3195919254111314816 & 04:15:17.50 & -07:40:49.1 & 04:15:17.58 & -07:40:50.0 & 5.01 & 0.19 & 0.23 & 3125 & M4.5 & $0.73\pm0.05$ & $-0.18\pm0.03$ & $-24.4\pm4.1$ & 13.34 & 28.12 & -- & -- \\
J042242-653429 & 4674832693495106176 & 04:22:42.79 & -65:34:29.7 & 04:22:42.68 & -65:34:29.0 & 75.49 & 0.19 & 0.22 & 3122 & M4.5 & $0.34\pm0.05$ & $0.18\pm0.02$ & $54.1\pm10.3$ & 15.36 & 28.69 & 2.426 & 0.021 \\
J043156-591741 & 4678831750426891904 & 04:31:56.75 & -59:17:41.5 & 04:31:56.75 & -59:17:40.5 & 62.86 & 0.59 & 0.60 & 3917 & K9 & $0.38\pm0.03$ & $0.30\pm0.02$ & $79.0\pm8.0$ & 15.26 & 29.17 & 10.629 & 0.295 \\
$\ldots$ & \multicolumn{17}{c}{} \\
\hline
\end{tabular}}
\tablefoot{Column (1) gives the ASKAP source name, and Column (2) gives the Gaia DR3 source identifier.
Columns (3)--(4) give the right ascension and declination reported in the official EMU Selavy component catalogs, while Columns (5)--(6) give the corresponding right ascension and declination measured in the Stokes \(V\) images.
Column (7) lists the Gaia distance.
Columns (8)--(11) give the Gaia color-derived stellar mass, radius, effective temperature, and spectral type \citep{2013ApJS..208....9P}.
Columns (12)--(13) give the peak Stokes \(I\) and signed Stokes \(V\) flux densities, respectively, together with their \(1\sigma\) local-rms uncertainties.
Column (14) gives the signed circular polarization fraction and its propagated \(1\sigma\) uncertainty. Columns (15)--(16) give the logarithmic Stokes~I radio luminosity and X-ray luminosity, respectively. Upper limits on $L_X$ are indicated by $<$. Columns (17)--(18) give the TARS rotation period and Rossby number. The first 15 rows are shown, the full table is available in machine-readable form.}

\end{table*}

\section{Results and discussion}
\label{sec:results_discussion}

\subsection{The Güdel--Benz relation}\label{subsec:gudel_benz}

\subsubsection{Sample-wide distribution}
\label{subsubsec:gb_distribution}

For many active stars, the radio and X-ray luminosities have been found to approximately follow the Güdel--Benz relation,
\[
    \frac{L_{\rm X}}{L_{\nu,{\rm R}}} = \kappa\,10^{15.5\pm0.5}~{\rm Hz},
\]
where \(\kappa\simeq1\) for dMe and dK stars, BY Dra-type binaries, and RS CVn binaries \citep{1993ApJ...405L..63G,1994A&A...285..621B}. This relation is commonly interpreted as evidence for a physical connection between non-thermal electrons and hot coronal plasma in active stellar coronae \citep{2002ARA&A..40..217G}. In this picture, magnetic reconnection accelerates electrons that produce non-thermal radio emission, while related magnetic heating produces thermal X-ray emission from the stellar corona. However, coherent or auroral-like radio emission can strongly deviate from this relation, with enhanced radio luminosity not necessarily accompanied by a corresponding increase in coronal X-ray luminosity \citep[e.g.][]{2001Natur.410..338B, 2021NatAs...5.1233C, 2021ApJ...919L..10P, 2026ApJ..1003L..48W}.

The classical G\"udel--Benz relation was originally established using radio observations at approximately \(5\)--\(9~{\rm GHz}\), whereas the EMU radio luminosities used in this work were measured at a central frequency of \(944~{\rm MHz}\). This difference in observing frequency may introduce systematic offsets and additional scatter. Following the approach adopted in previous studies, we do not extrapolate the EMU measurements to the \(5\)--\(9~{\rm GHz}\) frequency range, because reliable radio spectral indices are unavailable for most of the sources and coherent stellar radio emission may exhibit complex spectral structures or spectral turnovers that cannot be accurately described by a single power law \citep{2022ApJ...926L..30V,2024A&A...684A...3Y,2024PASA...41...84D,2026A&A...707A.193E}. We therefore compare the observed \(944~{\rm MHz}\) radio luminosities directly with the canonical relation and treat the latter as an empirical reference rather than a frequency-matched prediction.

With this caveat, we use the canonical relation to characterize the locations of the EMU G/K/M-type candidates in the \(L_{\rm X}\)--\(L_{\nu,{\rm R}}\) plane. The upper panel of Fig.~\ref{fig2} shows the X-ray luminosity as a function of the Stokes \(I\) radio luminosity for our sample. For comparison, we also show literature M dwarfs and previously identified activity-driven and auroral radio-emitting M dwarf candidates \citep{2021ApJ...919L..10P}. For our EMU sample, the X-ray luminosities and upper limits are derived from the eROSITA DR2 data in the 0.2--2.3 keV band \citep{2026A&A...712A.171R}. Among the 90 sources, 81 have eROSITA DR2 detections, 3 are not detected in eROSITA DR2 but have X-ray upper limits, and 6 have no available eROSITA DR2 constraint. We therefore use different symbols in Fig.~\ref{fig2} to distinguish sources detected in eROSITA DR2 from those with only X-ray upper limits; the six sources without X-ray constraints are not shown. The black solid line marks the \(\kappa=1\) Güdel--Benz relation, and the shaded area indicates the \(\pm0.5\) dex scatter. To quantify the displacement from this relation, we define
\[
    \Delta_{\rm GB}
    =
    \log_{10} L_{\rm X}
    -
    \log_{10} L_{\nu,{\rm R}}
    -
    15.5 .
\]
The lower panel of Fig.~\ref{fig2} shows this offset. With this definition, \(\Delta_{\rm GB}=0\) corresponds exactly to the canonical G\"udel--Benz relation. Increasingly negative values indicate progressively greater radio overluminosity, or equivalently X-ray weakness, relative to the canonical relation. In both panels, the EMU sources are color-coded by their absolute circular polarization fractions, \(|V|/I\), which provide an additional diagnostic of the radio emission process.

As shown in Fig.~\ref{fig2}, the EMU sample is systematically displaced below the canonical Güdel--Benz relation. Only \(3\) candidates, comprising \(2\) K-type candidates and \(1\) M-type candidate, lie within the adopted \(\pm0.5\) dex scatter region, while the remaining sources are located below it. Interestingly, the G- and K-type candidates appear to show more modest offsets from the Güdel--Benz relation than the M-type candidates, with most of them having \(\Delta_{\rm GB}\gtrsim -1.2\) dex. In contrast, many of the M-type candidates show larger negative offsets, extending down to \(\Delta_{\rm GB}\simeq -2.77\) dex. This difference may reflect differences in the dominant radio emission regimes, but it may also be affected by the smaller number of G/K-type candidates and by selection effects. Nevertheless, the overall displacement indicates that most EMU sources are radio-overluminous relative to ordinary Güdel--Benz-like active stars.

For sources with only eROSITA DR2 upper limits, the true X-ray luminosities can only be lower than the plotted values, so their true \(\Delta_{\rm GB}\) values may be even more negative. The color coding in Fig.~\ref{fig2} shows no strong systematic trend between the circular polarization fraction and the offset from the Güdel--Benz relation. A Spearman rank test between \(|V|/I\) and \(\Delta_{\rm GB}\) gives \(\rho_{\rm S}=-0.21\) and \(p=0.06\). Here, \(\rho_{\rm S}\) is the rank correlation coefficient, and \(p\) is the corresponding two-sided null-hypothesis probability. Thus, high circular polarization is useful for identifying radio-enhanced stellar emitters, but the magnitude of the Güdel--Benz offset is likely controlled by additional factors.

The comparison with literature M dwarfs provides useful context. Some literature M dwarfs lie close to the Güdel--Benz relation, consistent with radio emission linked to coronal magnetic activity. In contrast, the M-type subsample of the EMU sources predominantly occupies the radio-overluminous region of the \(L_{\rm X}\)--\(L_{\nu,{\rm R}}\) plane. Their offsets partly overlap with those of previously reported activity-driven and auroral radio-emitting M dwarf candidates \citep{2021ApJ...919L..10P}, although most EMU M-type sources do not reach the extremely X-ray-weak regime occupied by the strongest auroral candidates.

These results are consistent with the fact that the sample was selected through significant circular polarization. In stellar radio sources, strong circular polarization often indicates emission processes that are sensitive to magnetic geometry, beaming, and coherent plasma conditions \citep[e.g.][]{1985ARA&A..23..169D,2001Natur.410..338B,2019ApJ...871..214V,2021NatAs...5.1233C,2026ApJ..1003L..48W}. The location of the EMU sources below the Güdel--Benz relation therefore suggests that their radio luminosities are not simply tracing the same coronal energy release responsible for their X-ray emission. Instead, the sample likely contains a mixture of emission regimes rather than a single homogeneous class. Some sources may be powered by coherent or magnetospheric emission, while others may represent strongly circularly polarized gyrosynchrotron emission or active binary systems. Importantly, the systematic displacement in Fig.~\ref{fig2} should not be interpreted as evidence that nearby G/K/M-type stars in general violate the Güdel--Benz relation. Rather, it shows that Stokes  \(V\)-based selection efficiently identifies a subset of nearby late-type stars whose radio emission is enhanced relative to their coronal X-ray output.

\subsubsection{Representative individual systems}
\label{subsubsec:gb_individual}

\begin{figure}
\centering
\includegraphics[width=0.5\textwidth]{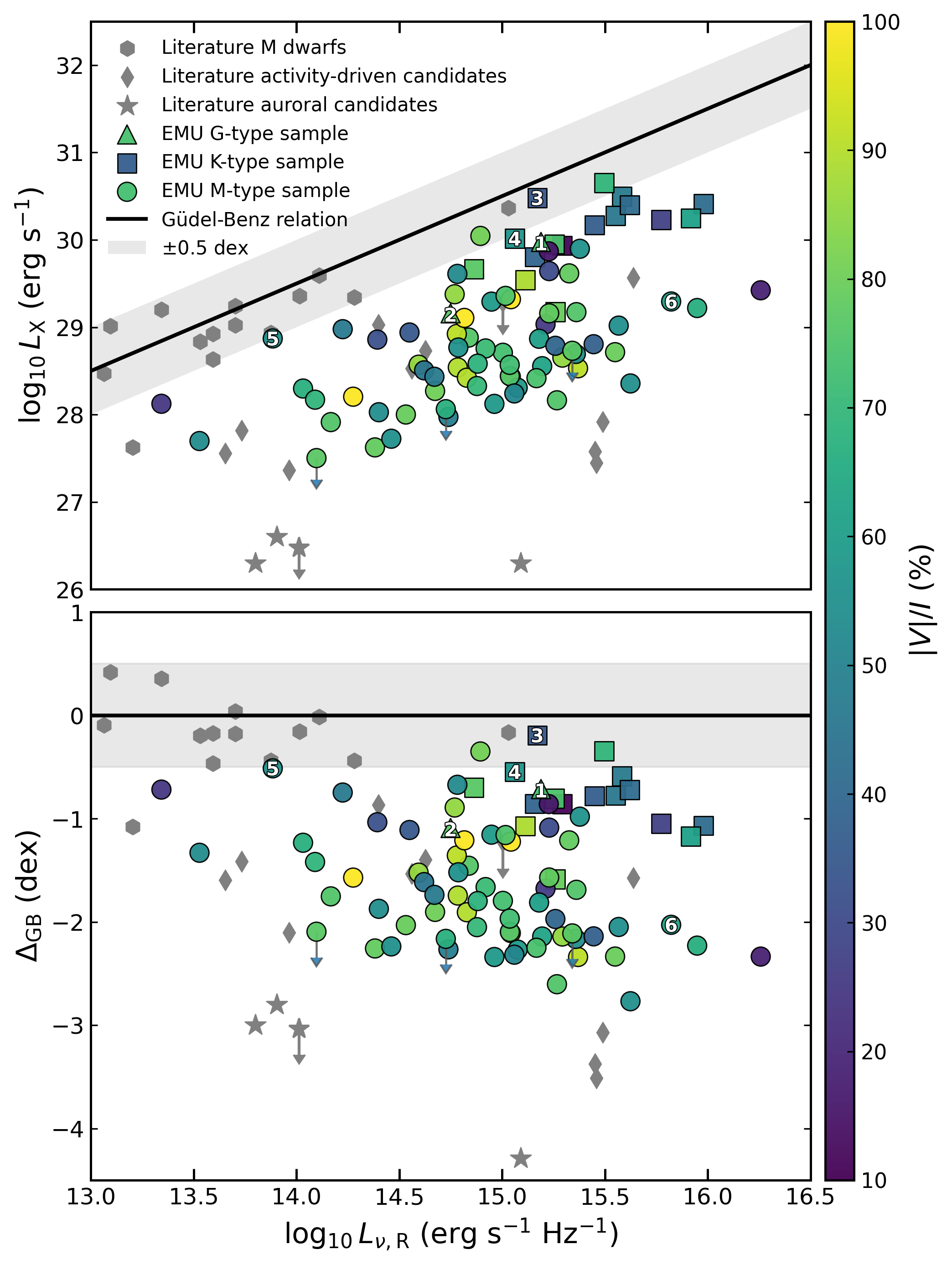}

\caption{Güdel--Benz relation comparison for the EMU G/K/M-type sample and literature M dwarfs. Top: \(\log_{10}L_{\rm X}\) versus \(\log_{10}L_{\nu,{\rm R}}\), where \(L_{\rm X}\) is the X-ray luminosity and \(L_{\nu,{\rm R}}\) is the radio luminosity. The black solid line shows the canonical Güdel--Benz relation, \(L_{\rm X}/L_{\nu,{\rm R}}=10^{15.5}~{\rm Hz}\), and the shaded region indicates the adopted \(\pm0.5\) dex scatter \citep{1993ApJ...405L..63G,1994A&A...285..621B}. Bottom: offset from the Güdel--Benz relation, defined as \(\Delta_{\rm GB}=\log_{10}L_{\rm X}-\log_{10}L_{\nu,{\rm R}}-15.5\), as a function of radio luminosity. EMU sources are shown as colored symbols according to their absolute circular polarization fraction, \(\lvert V\rvert/I\), with downward arrows indicating eROSITA DR2 X-ray upper limits. Triangles, squares, and circles denote G-, K-, and M-type candidates, respectively. Literature M dwarfs, activity-driven candidates, and auroral radio-emitting M dwarf candidates from \citet{2021ApJ...919L..10P} are shown as gray hexagons, diamonds, and stars, respectively. The numbers within the EMU symbols in both panels identify the six representative systems discussed individually in Sect.~\ref{subsubsec:gb_individual}, following the order in which they are listed there.}
\label{fig2}
\end{figure}

To place the population-level results in a more specific physical context, we examine six representative EMU sources individually. These sources are numbered 1--6 below, with the same numbers shown within their symbols in both panels of Fig.~\ref{fig2}. They comprise both G-type candidates in the sample, two K-type candidates located close to the canonical G\"udel--Benz relation, one M-type candidate close to the relation, and one M-type candidate with a pronounced radio excess. The spectral types adopted in the following analysis are photometric classifications inferred from Gaia colors.

\begin{enumerate}

\item
ASKAP J134912$-$754947 is associated with CD$-$75\,652, located at a distance of approximately \(83~{\rm pc}\), and is photometrically classified as G9 in this work. SIMBAD classifies it as a T Tauri-type object, consistent with its young-star nature. Previous studies have proposed CD$-$75\,652 as a member of the Argus Association and measured a rotation period of approximately \(2.27~{\rm d}\) \citep{2009A&A...508..833D,2011A&A...532A..10M}. Its relatively modest offset of \(\Delta_{\rm GB}=-0.71\) dex may therefore be related to enhanced coronal activity sustained by its youth and rapid rotation. However, its high circular polarization fraction, \(\lvert V\rvert/I=73.7\%\), suggests that coherent emission or a highly polarized magnetospheric component may also contribute to its radio emission.

\item
ASKAP J162829$-$700501 is associated with \(\zeta\)~TrA, a G0-type candidate located at a distance of \(12.1~{\rm pc}\). The system is a known spectroscopic binary with a nearly circular orbit and an orbital period of approximately \(13~{\rm d}\) \citep{2004A&A...424..727P,2004MNRAS.352..975S}. Its short-period binary configuration may help sustain enhanced magnetic activity and coronal X-ray emission. The source has an offset of \(\Delta_{\rm GB}=-1.09\) dex and a circular polarization fraction of \(\lvert V\rvert/I=76.9\%\). Although it remains radio-overluminous relative to the canonical relation, the combination of its binary nature, coronal X-ray emission, and highly polarized radio emission suggests that both coronal activity and an additional magnetospheric or coherent emission component may be present.

\item
Among the K-type candidates, ASKAP J160330$-$574638 is associated with \(\iota^{1}\)~Nor~C, a K2-type candidate located at a distance of \(41.1~{\rm pc}\). It is the source closest to the canonical G\"udel--Benz relation in our sample, with \(\Delta_{\rm GB}=-0.19\) dex and a circular polarization fraction of \(\lvert V\rvert/I=34.6\%\). The \(\iota^{1}\)~Nor system is a hierarchical multiple system, and component C is itself a close double-lined spectroscopic binary with an orbital period of \(0.82~{\rm d}\). It has also been classified as a suspected RS~CVn-type system and was previously included in a catalog of radio-emitting stars \citep{2017ARep...61...80S,2024PASA...41...84D,2025AJ....170..143T}. Such a short orbital period is expected to favor tidal synchronization and rapid rotation, which can sustain strong magnetic activity, coronal X-ray emission, and non-thermal radio emission. Its active-binary nature therefore provides a plausible explanation for why the source remains close to the G\"udel--Benz relation despite its significant circular polarization.

\item
ASKAP J081351$-$073824 is associated with BD$-$07\,2388, a K3-type candidate located at a distance of \(50.1~{\rm pc}\). The source lies marginally below the lower boundary of the adopted \(\pm0.5\) dex scatter region of the canonical G\"udel--Benz relation, with \(\Delta_{\rm GB}=-0.55\) dex, and has a circular polarization fraction of \(\lvert V\rvert/I=57.0\%\). BD$-$07\,2388 has previously been classified as a young member of the AB Doradus association \citep{2018MNRAS.474.4956F}. ASAS photometry yielded a rotation period of approximately \(0.33~{\rm d}\) \citep{2012AcA....62...67K}. Spectropolarimetric observations also revealed a strong and complex large-scale magnetic field with a surface-averaged strength of approximately \(195~{\rm G}\) \citep{2018MNRAS.474.4956F}. In addition, high-resolution imaging identified a close companion at a separation of \(0.11~{\rm arcsec}\) \citep{2015A&A...580A..88E}. Its youth, rapid rotation, and strong magnetic field provide a natural explanation for its strong magnetic and coronal activity and its relatively small G\"udel--Benz offset.

\item
Among the M-type candidates, ASKAP J074911$-$764211 is associated with COCONUTS-2A (L~34$-$26), an M3.5-type candidate located at a distance of \(10.9~{\rm pc}\). The source lies marginally below the adopted G\"udel--Benz scatter region, with \(\Delta_{\rm GB}=-0.51\) dex and a circular polarization fraction of \(\lvert V\rvert/I=56.1\%\). COCONUTS-2A is a relatively young and active M dwarf exhibiting H$\alpha$, X-ray, and ultraviolet emission, with a rotation period of \(2.83~{\rm d}\) and an estimated age of \(150\)--\(800~{\rm Myr}\) \citep{2021ApJ...916L..11Z}. Its youth and rapid rotation may help explain its relatively small G\"udel--Benz offset.

\item
As an example of an M-type candidate with a pronounced radio excess, ASKAP J181335$-$604720 is located at a distance of approximately \(84~{\rm pc}\) and is photometrically classified as M4 in this work. It has \(\Delta_{\rm GB}=-2.03\) dex and a circular polarization fraction of \(\lvert V\rvert/I=61.9\%\). Using strictly simultaneous ASKAP and TESS observations, \citet{2026ApJ..1003L..48W} detected recurrent broadband radio pulses across \(800\)--\(1088~{\rm MHz}\). The pulses recur with a period of \(5.607~{\rm h}\), consistent with the stellar rotation period. Their peak circular polarization fractions approach \(100\%\), and the inferred brightness temperature exceeds \(1.8\times10^{12}~{\rm K}\), ruling out incoherent emission mechanisms and supporting an electron cyclotron maser origin. This coherent magnetospheric emission provides a natural explanation for the substantial displacement of ASKAP J181335$-$604720 from the classical G\"udel--Benz relation.
\end{enumerate}

Taken together, these individual sources provide physical context for the distribution shown in Fig.~\ref{fig2}. Considering only sources with X-ray detections, the median offsets of the G-, K-, and M-type candidates are \(\Delta_{\rm GB}=-0.90\), \(-0.79\), and \(-1.75\) dex, respectively. In the present sample, the K-type candidates generally show smaller offsets than the M-type candidates, whereas the presence of only two G-type candidates prevents a meaningful population-level conclusion for this class. The G- and K-type sources discussed above are young rapid rotators or members of close or multiple systems. Their youth, rapid rotation, or multiplicity may enhance magnetic and coronal activity, providing a possible explanation for their relatively small offsets from the G\"udel--Benz relation \citep{2022ApJ...926L..30V}. In contrast, ASKAP J181335$-$604720 provides direct evidence that coherent electron cyclotron maser emission can produce a substantial radio excess in at least one source. The observed distribution of offsets may therefore reflect the combined effects of stellar age, rotation, multiplicity, magnetic activity, radio emission mechanism, and sample selection.

\subsection{Constraints on the radio emission mechanism}
\label{subsec:radio_mechanism}

Brightness temperature can provide useful constraints on the radio emission mechanism when the angular size of the emitting region is known. For incoherent gyrosynchrotron emission, very high brightness temperatures are difficult to sustain because of inverse-Compton losses and opacity effects; values approaching or exceeding \(T_{\rm b}\sim10^{12}\) K are therefore difficult to explain without invoking coherent emission or strong beaming \citep{1969ApJ...155L..71K, 1985ARA&A..23..169D}. In contrast, coherent processes, such as plasma emission and ECM emission, can produce much higher brightness temperatures and, in many cases, large circular-polarization fractions \citep[e.g.][]{1985ARA&A..23..169D, 2006A&ARv..13..229T, 2008ApJ...684..644H, 2019ApJ...871..214V,2021NatAs...5.1233C, 2025Natur.647..603C}. 

In our EMU sample, the observed circular polarization and radio excess relative to the G\"udel--Benz relation suggest that coherent emission may contribute to some sources, although these properties do not uniquely determine the emission mechanism. The radio-emitting regions remain unresolved on stellar scales, and their sizes are not directly constrained. For close binaries in particular, Gaia photometry may also be affected by blending between components, and the component responsible for the radio emission may be uncertain. Brightness-temperature estimates would therefore be highly uncertain. Future analyses of dynamic spectra and variability timescales, together with independent constraints on the emitting-region sizes, would help distinguish between emission mechanisms for these sources.

\subsection{Stellar parameters, rotation, and radio activity}
\label{subsec:stellar_rotation_radio}

We next examine whether the radio output depends on the underlying stellar parameters and rotation. For this purpose, we used the Gaia color-derived stellar parameters \citep{2013ApJS..208....9P}, including stellar mass (\(M_\star\)), radius (\(R_\star\)), and effective temperature (\(T_{\rm eff}\)), together with the rotation periods (\(P_{\rm rot}\)) from the TESS All-Sky Rotation Survey (TARS; \citealt{2026ApJS..284...75B}), where available. We characterize the radio output using the observed Stokes \(I\) radio luminosity, \(L_{\nu,{\rm R}}\). We also used the Rossby number \(Ro=P_{\rm rot}/\tau_{\rm conv}\) as a rotation-normalized activity parameter, where the convective turnover time \(\tau_{\rm conv}\) was estimated from the Gaia color-based stellar parameters following the empirical prescription of \citet{2018MNRAS.479.2351W}. The Rossby number is widely used in studies of cool-star magnetic activity because it accounts for the mass dependence of convection \citep[e.g.][]{1984ApJ...279..763N, 2011ApJ...743...48W,2018MNRAS.479.2351W, 2024ApJ...977...50H, 2025ApJ...992...97H}.

\begin{figure}
\centering
\includegraphics[width=0.45\textwidth]{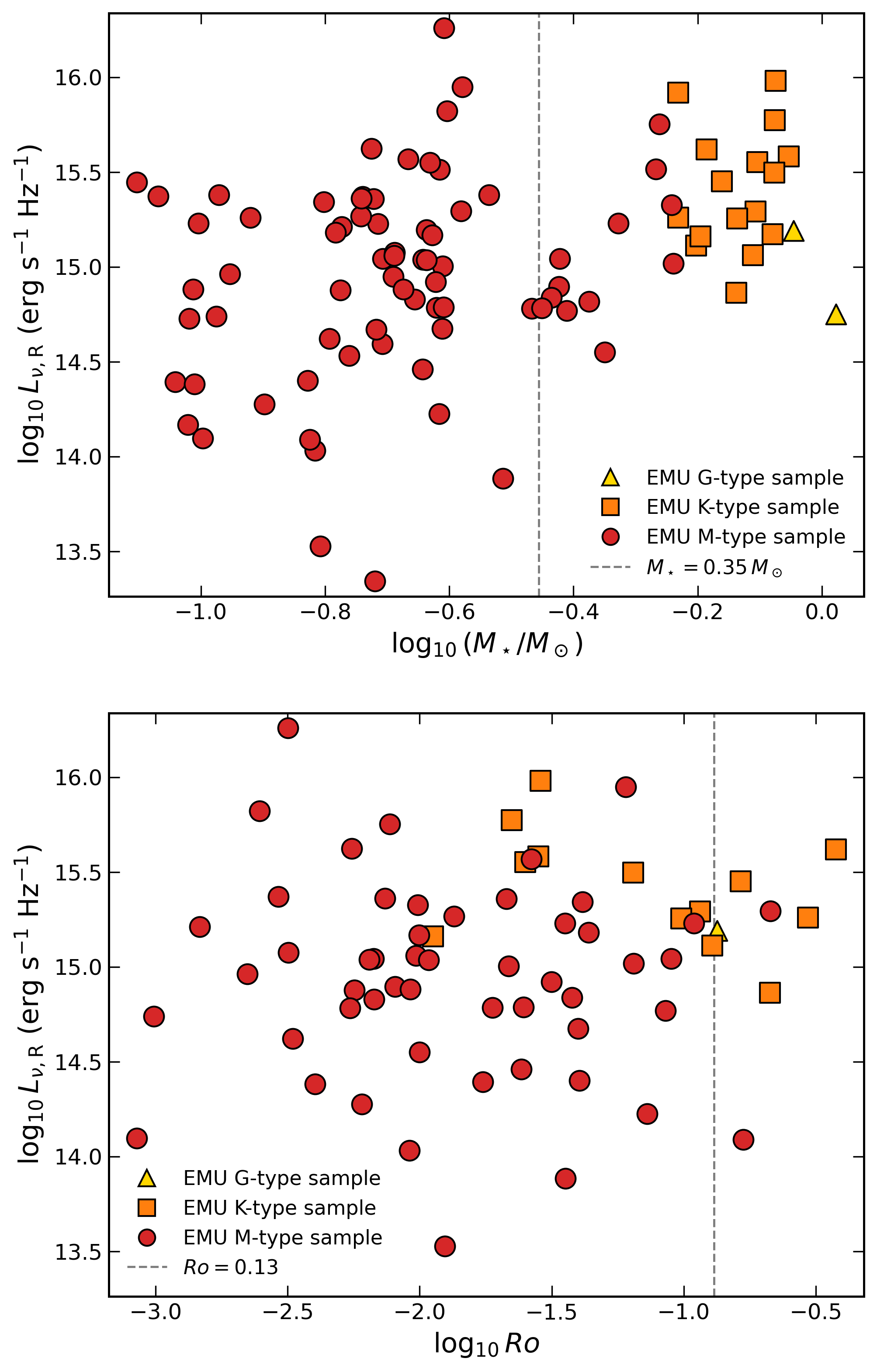}

\caption{Radio luminosity as a function of stellar mass and Rossby number for the EMU G/K/M-type sample. Top: \(\log_{10}L_{\nu,{\rm R}}\) as a function of \(\log_{10}M_\star\). The vertical dashed line marks \(M_\star=0.35~M_\odot\), approximately corresponding to the transition between partially and fully convective low-mass stars \citep{1997A&A...327.1039C,2008MNRAS.390..567M}. Bottom: \(\log_{10}L_{\nu,{\rm R}}\) as a function of \(\log_{10}Ro\) for the subset of sources with TARS rotation periods and estimated Rossby numbers. The vertical dashed line marks \(Ro=0.13\), close to the canonical saturation threshold for chromospheric and coronal activity indicators in cool stars \citep{2018MNRAS.479.2351W}. Filled yellow triangles, orange squares, and red circles denote G-, K-, and M-type candidates, respectively.}
\label{fig4}
\end{figure}

The Gaia color-derived parameters indicate that the EMU sample encompasses
a broad range of nearby G-, K-, and M-type stellar candidates, with \(T_{\rm eff}\simeq2377\)--\(5916~{\rm K}\), \(M_\star\simeq0.08\)--\(1.05~M_\odot\), and \(R_\star\simeq0.10\)--\(1.09~R_\odot\), broadly corresponding to photometric spectral types from G0 to M9. The upper panel of Fig.~\ref{fig4} shows the Stokes \(I\) radio luminosity as a function of stellar mass. A Spearman rank test gives \(\rho_{\rm S}=0.36\) and \(p=4.34\times10^{-4}\), indicating a weak positive correlation between radio luminosity and stellar mass in the full sample. However, the correlation is not statistically significant when the K- and M-type candidates are considered separately, with \(\rho_{\rm S}=0.34\) and \(p=0.19\) for the K-type candidates and \(\rho_{\rm S}=0.22\) and \(p=0.07\) for the M-type candidates. The presence of only two G-type candidates prevents a separate statistical test for this class. Taken together, these results indicate a weak increase in radio luminosity with stellar mass across the combined G/K/M-type sample, although the current data do not show a significant mass dependence within the individual spectral-type subsamples. The vertical dashed line in the upper panel of Fig.~\ref{fig4} marks \(M_\star=0.35~M_\odot\), approximately corresponding to the transition between partially and fully convective low-mass stars \citep{1997A&A...327.1039C,2008MNRAS.390..567M}. No clear change in radio luminosity is apparent across this approximate fully convective boundary.

The lower panel of Fig.~\ref{fig4} shows \(L_{\nu,{\rm R}}\) as a function of Rossby number for the \(66\) sources with valid rotation periods and Rossby-number estimates. We find no statistically significant monotonic correlation between radio luminosity and either Rossby number (\(\rho_{\rm S}=0.12\), \(p=0.32\)) or rotation period (\(\rho_{\rm S}=-0.10\), \(p=0.44\)). Moreover, \(59\) of the \(66\) sources lie below the commonly adopted coronal saturation threshold of \(Ro=0.13\) \citep{2018MNRAS.479.2351W}. The sample therefore provides limited coverage of the unsaturated regime in which a conventional rotation--activity relation would be most readily tested.

These results show that, among the radio-detected EMU sources, the observed radio luminosity is not significantly correlated with either rotation period or Rossby number. Previous studies of M dwarfs and ultracool dwarfs have reported an anticorrelation between bolometrically normalized radio activity and Rossby number \citep[e.g.][]{2012ApJ...746...23M}. To facilitate a more direct comparison, we additionally used \(L_{\nu,{\rm R}}/L_{\rm bol}\) as a measure of radio activity, where \(L_{\rm bol}\) was calculated from the Gaia color-derived stellar parameters. The normalized radio activity also exhibits a significant anticorrelation with Rossby number in our sample, with \(\rho_{\rm S}=-0.53\) and \(p=5.15\times10^{-6}\). This result is therefore qualitatively consistent with previous findings for M dwarfs and ultracool dwarfs.

The interpretation of this normalized relation nevertheless requires caution. The quantity \(L_{\nu,{\rm R}}/L_{\rm bol}\) is itself significantly anticorrelated with stellar mass, while the Rossby number also depends on stellar mass through the mass-dependent convective turnover time. The observed relation between \(L_{\nu,{\rm R}}/L_{\rm bol}\) and Rossby number may therefore partly reflect their shared dependence on stellar mass and cannot be attributed entirely to a direct effect of rotation on the instantaneous radio luminosity. In addition, stellar radio variability and source-to-source differences in duty cycle may increase the scatter in the observed radio luminosities. We therefore do not interpret the absence of a correlation between unnormalized radio luminosity and rotation as evidence that the radio activity has entered a saturated regime.

\subsection{Rotation and the detectability of circularly polarized radio emission}
\label{subsec:rotation_detection_fraction}

To determine whether stellar rotation affects the detectability of circularly polarized radio emission, we measured the observed EMU Stokes \(V\) detection rate within a parent sample of stars with measured rotation periods.

We constructed the parent sample from the quality-controlled GCNS, applying the same color--magnitude selection criteria used to define the G/K/M-type candidates in Sect.~\ref{subsec:gaia_selection}. We then restricted this sample to the union of the valid-pixel footprints of the 549 EMU Stokes \(V\) images, yielding \(70\,563\) Gaia G/K/M-type candidates within the EMU footprint. Cross-matching these sources with TARS \citep{2026ApJS..284...75B} identified \(14\,291\) stars with valid rotation periods and Rossby-number estimates. Of the sources in the final EMU Stokes \(V\)-selected sample, \(66\) belong to this rotation parent sample, corresponding to an overall observed detection rate of \(66/14\,291=0.462\%\). This rate is similar to the \(0.5\pm0.1\%\) detection fraction reported by \citet{2021NatAs...5.1233C} for M1.5--M6.0 dwarfs within \(50~{\rm pc}\) at \(144~{\rm MHz}\), although the parent-sample definitions and survey selection criteria differ.

\begin{figure}
\centering
\includegraphics[width=0.45\textwidth]{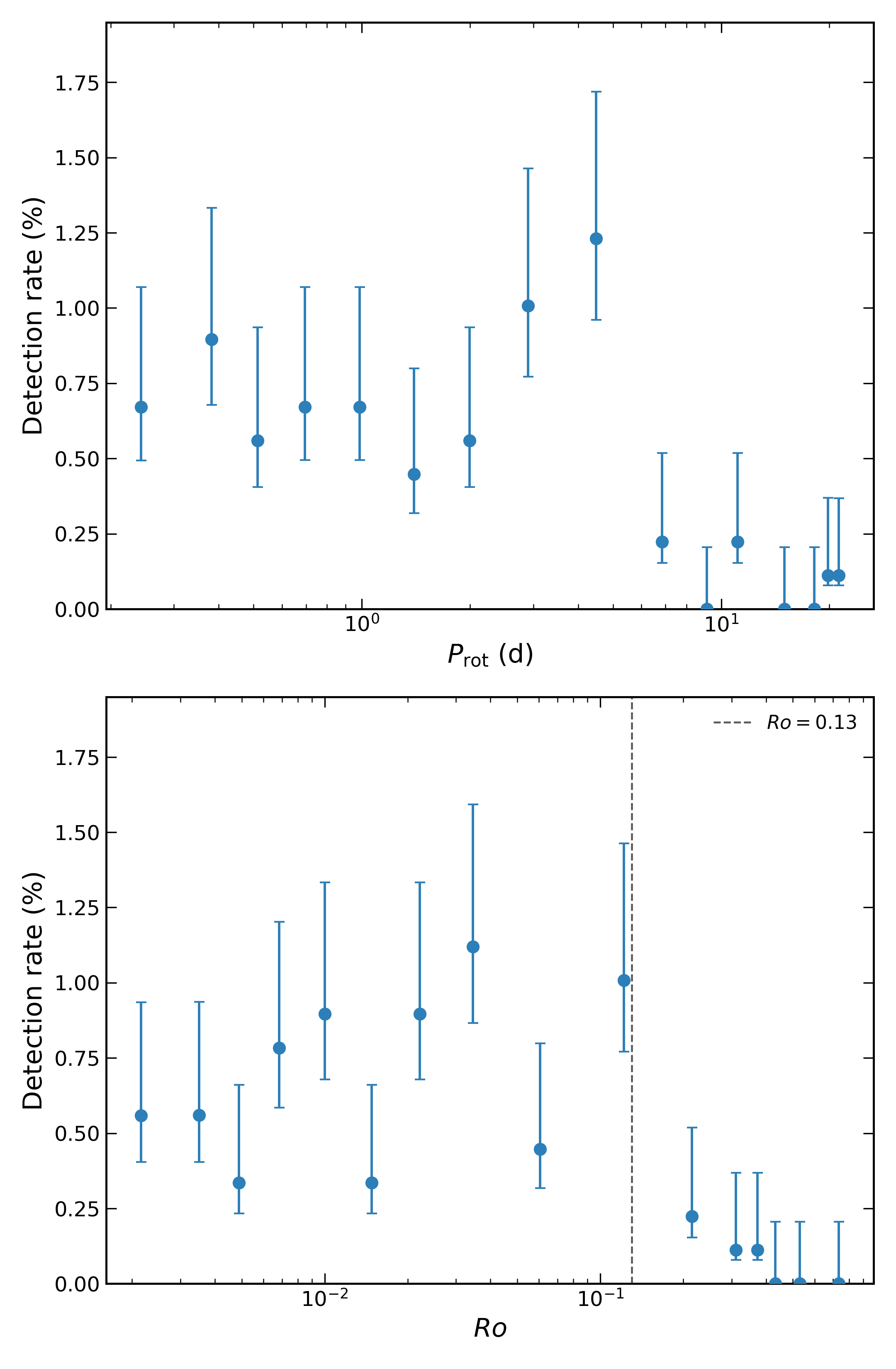}

\caption{Observed EMU Stokes \(V\) detection rate as a function of rotation period (top) and Rossby number (bottom). The error bars show the \(1\sigma\)-equivalent binomial intervals calculated following \citet{2011PASA...28..128C}. The vertical dashed line in the bottom panel marks the canonical coronal-activity saturation threshold at \(Ro=0.13\) \citep{2018MNRAS.479.2351W}.}
\label{fig55}
\end{figure}

We then divided the parent sample into sixteen approximately equal-population bins separately in \(P_{\rm rot}\) and \(Ro\) and calculated the observed detection rate in each bin. Each bin contains \(893\)--\(894\) parent stars, and the numbers of radio detections were not constrained to be equal. The points in Fig.~\ref{fig55} are plotted at the median \(P_{\rm rot}\) or \(Ro\) of the parent stars in the corresponding bin. The error bars represent the \(1\sigma\)-equivalent binomial intervals calculated following \citet{2011PASA...28..128C}. As shown in Fig.~\ref{fig55}, the detection rate remains broadly elevated across the bins with shorter rotation periods and smaller Rossby numbers before decreasing markedly toward longer periods and larger Rossby numbers. However, the detection rate does not follow a smooth monotonic trend among the more rapidly rotating bins. The vertical dashed line in the bottom panel of Fig.~\ref{fig55} marks the canonical coronal-activity saturation threshold at \(Ro=0.13\) \citep{2018MNRAS.479.2351W}. Although the detection rates are generally higher below this threshold, the binned results do not establish a sharp transition in radio detectability at \(Ro=0.13\). \citet{2024A&A...684A...3Y} found that
radio detectability changes across the M-dwarf sequence, with a transition near spectral type M4 that may be related to the onset of full convection, and separately suggested that rapid rotation may enhance stellar radio detectability. Our rotation-based results are qualitatively consistent with the latter suggestion but do not directly test the proposed connection with the M4 fully convective transition.

To quantify these trends independently of the adopted binning, we applied univariate logistic regression to the individual stars in the parent sample. For each star, the response variable was set to one if it was detected in EMU Stokes \(V\) and zero otherwise. The model is expressed as
\[
\ln\left(\frac{p_i}{1-p_i}\right)
=
\alpha+\beta\log_{10}X_i,
\]
where \(p_i\) is the probability that the \(i\)-th star is detected, and \(X_i\) is either \(P_{\rm rot}\) or \(Ro\). The intercept \(\alpha\) and slope \(\beta\) were estimated by maximizing the Bernoulli likelihood of the individual detection and non-detection outcomes. The coefficient \(\beta\) describes the change in the log odds of detection per dex increase in \(X_i\), and the corresponding odds ratio is \(\exp(\beta)\). For rotation period, we obtain \(\beta=-0.83\pm0.20\), corresponding to an odds ratio of \(0.44\) per dex increase in \(P_{\rm rot}\). The likelihood-ratio test yields \(p=1.50\times10^{-5}\). For Rossby number, we obtain \(\beta=-0.57\pm0.16\), corresponding to an odds ratio of \(0.56\) per dex increase in \(Ro\). The likelihood-ratio test yields \(p=1.30\times10^{-4}\). These results demonstrate that the probability of detecting circularly polarized radio emission decreases significantly toward longer rotation periods and larger Rossby numbers.

Because rotation, stellar mass, and distance may be correlated in the parent sample, we repeated the analysis using multivariable logistic-regression models that included stellar mass and distance as additional covariates, with distance entered in logarithmic form. The rotation dependence remained significant after accounting for these variables. For the rotation-period model, the rotation coefficient is \(\beta=-1.05\pm0.22\) (\(p=1.18\times10^{-6}\)), corresponding to an odds ratio of \(0.35\) per dex increase in \(P_{\rm rot}\). For the Rossby-number model, the rotation coefficient is \(\beta=-1.04\pm0.22\) (\(p=2.85\times10^{-6}\)), also corresponding to an odds ratio of \(0.35\) per dex increase in \(Ro\). The enhanced Stokes \(V\) detection fraction among rapid rotators therefore cannot be explained solely by differences in their stellar-mass or distance distributions.

Taken together, the binned detection fractions and logistic-regression results show that rapid rotation is significantly associated with a higher probability of detecting EMU Stokes \(V\) emission. This dependence remains significant after accounting for stellar mass and distance, indicating that it is not driven by these basic differences within the parent sample. Although the visibility of Stokes \(V\) emission may also be affected by magnetic geometry, beaming, variability, and rotational phase, the consistent results obtained using both \(P_{\rm rot}\) and \(Ro\) provide strong evidence that stellar rotation is an important predictor of the detectability of circularly polarized radio emission.

\subsection{Nature and surface density of the circularly polarized source population}
\label{subsec:remaining_sources}

Of the \(307\) independent circularly polarized radio sources, \(110\) have at least one candidate GCNS counterpart within the adopted matching radius. Of these, \(107\) have a unique GCNS counterpart, while \(3\) have multiple possible GCNS counterparts. The remaining \(197\) sources have no GCNS counterpart. To further investigate the nature of these \(197\) sources, we searched SIMBAD for cataloged objects within \(5^{\prime\prime}\) of each radio position. We found a unique SIMBAD candidate counterpart for \(141\) sources, multiple possible counterparts for \(18\) sources, and no SIMBAD candidate for \(38\) sources. Among the \(141\) sources with unique SIMBAD candidate counterparts, \(76\) are classified as stars or stellar systems, \(63\) as pulsars, \(1\) as a high-energy source, and \(1\) as a radio source. The stellar candidates identified through SIMBAD were not included in our GCNS-based stellar sample, possibly because they lie beyond \(100~{\rm pc}\) or fail one or more of the astrometric, photometric, or color--magnitude criteria adopted in constructing the sample. Combining the GCNS and SIMBAD matching results, \(248\) of the \(307\) radio sources (\(80.8\%\)) have a unique catalog candidate counterpart, \(21\) (\(6.8\%\)) have multiple possible counterparts, and \(38\) (\(12.4\%\)) remain without a catalog candidate. These results indicate that most of the circularly polarized radio sources are positionally associated with previously cataloged stars, stellar systems, or pulsars.

Even with our circular-polarization selection criterion of $\lvert V\rvert/I\geq10\%$, we detected 63 pulsars. We rechecked their cataloged Stokes~I and V peak flux densities and the calculation of their fractional circular polarization, finding no calculation errors. We then cross-matched these pulsars with the MeerKAT TPA polarimetry catalog of \citet{2023MNRAS.520.4582P}, identifying 48 pulsars in common. Of these, 44 have both linear and net circular polarization measurements in the sub-band centered near 944~MHz. Among these 44 pulsars, 41 have absolute net circular polarization fractions with central values of at least 10\%. These independent measurements therefore support the conclusion that many pulsars in our sample can exhibit intrinsic circular polarization fractions of at least 10\%.

The union of the usable EMU Stokes \(V\) image footprints analyzed in this study covers approximately \(11\,046~{\rm deg}^{2}\), after accounting for overlaps between fields. The \(307\) independent circularly polarized sources therefore correspond to an observed surface density of approximately \(2.8\times10^{-2}~{\rm deg}^{-2}\) under our selection criteria. For comparison, V-LoTSS detected \(68\) circularly polarized sources over \(5634~{\rm deg}^{2}\), corresponding to approximately \(1.2\times10^{-2}~{\rm deg}^{-2}\) \citep{2023A&A...670A.124C}. Combining the \(33\) stellar detections, \(37\) known pulsars, and \(6\) unclassified circularly polarized sources reported from RACS gives a nominal surface density of approximately \(2.2\times10^{-3}~{\rm deg}^{-2}\) over \(34\,159~{\rm deg}^{2}\) \citep{2021MNRAS.502.5438P}. The \(7\) highly circularly polarized sources detected over approximately \(265~{\rm deg}^{2}\) in the VAST Galactic Center pilot survey correspond to approximately \(2.6\times10^{-2}~{\rm deg}^{-2}\) \citep{2022MNRAS.516.5972W}. The observed surface density obtained here is therefore higher than those of V-LoTSS and RACS and comparable to that of the VAST Galactic Center pilot survey. However, differences in observing frequency, sensitivity, sky coverage, cadence, and source-selection criteria prevent a direct quantitative comparison among these surveys. The relatively high source yield nevertheless demonstrates the potential of deep EMU Stokes \(V\) observations for identifying circularly polarized radio sources at frequencies near \(1~{\rm GHz}\).

The \(38\) sources without a GCNS or SIMBAD candidate constitute a particularly interesting subset of the sample. Their lack of a catalog association does not necessarily imply that they represent previously unknown source classes, because genuine counterparts may be fainter than the limits of existing catalogs or may not yet have been classified in SIMBAD. Based on the source populations identified in previous circular-polarization surveys, plausible interpretations include previously uncataloged pulsars, optically faint ultracool dwarfs or brown dwarfs, magnetically active stars beyond \(100~{\rm pc}\), compact binary systems, and other coherent radio emitters \citep{2021MNRAS.502.5438P,2023A&A...670A.124C}. The high overall catalog-association rate supports the astrophysical nature of most of the sample, while the unassociated sources provide promising targets for expanding the known population of circularly polarized radio emitters.

\section{Summary}
\label{sec:summary}

Using data from the EMU survey, we conducted a search for circularly polarized radio sources and performed a detailed analysis of the nearby G/K/M-type candidates identified through cross-matching with the GCNS. By combining the EMU radio measurements with Gaia-based stellar parameters, eROSITA DR2 X-ray constraints, and TARS rotation periods, we investigated the radio properties, coronal activity, and rotation dependence of the sample. Our main results are summarized as follows.

\begin{enumerate}

\item From the EMU survey, we identified \(90\) circularly polarized radio-emitting G/K/M-type candidates within \(100~{\rm pc}\), comprising \(2\) G-type, \(16\) K-type, and \(72\) M-type candidates. The sample was constructed using Stokes \(V\)-based radio selection, proper-motion-corrected cross-matching with the GCNS, and CMD-based selection.

\item The EMU sample is systematically displaced below the canonical Güdel--Benz relation, indicating that most sources are radio-overluminous relative to ordinary coronal active stars, with radio emission enhanced relative to their coronal X-ray output.

\item Among the detected sources, the radio luminosity, \(L_{\nu,{\rm R}}\), is positively correlated with stellar mass. For the \(66\) detected sources with valid rotation measurements, \(L_{\nu,{\rm R}}\) shows no significant correlation with either rotation period or Rossby number. However, when normalized by the bolometric luminosity, \(L_{\nu,{\rm R}}/L_{\rm bol}\) is significantly correlated with Rossby number, whereas its correlation with rotation period remains statistically insignificant.

\item The Stokes \(V\) detection rate shows a significant dependence on rotation, with rapidly rotating stars having higher detection rates. This trend remains significant after accounting for stellar mass and distance. Rapid rotation is therefore more strongly associated with the occurrence or detectability of circularly polarized radio emission than with the radio luminosity of the detected sources.

\item Combining the GCNS and SIMBAD cross-matching results, \(248\) of the \(307\) circularly polarized radio sources (\(80.8\%\)) have a unique cataloged candidate counterpart, \(21\) (\(6.8\%\)) have multiple possible counterparts, and \(38\) (\(12.4\%\)) remain unassociated. The uniquely associated sources are predominantly stars, stellar systems, and pulsars, indicating that most of the circularly polarized radio sources detected in this search belong to previously recognized Galactic source populations.

\end{enumerate}

The results presented above demonstrate the value of circular polarization as a selection tool for identifying radio-enhanced nearby G/K/M-type stars in wide-field radio surveys. The systematic displacement of the EMU sources below the G\"udel--Benz relation, together with their strong circular polarization, indicates that ordinary coronal gyrosynchrotron emission may not fully explain the radio properties of all sources \citep[e.g.][]{2001Natur.410..338B,2021NatAs...5.1233C,2021ApJ...919L..10P}. However, these diagnostics do not establish a common emission mechanism for the full sample, which may include coherent magnetospheric emitters, highly polarized incoherent emitters, and active binary systems. The significant dependence of the Stokes \(V\) detection rate on stellar rotation further suggests that rotation may primarily influence the occurrence, beaming, geometry, or duty cycle of detectable circularly polarized emission.

Because most EMU detections are based on single-epoch observations, geometric and temporal effects can strongly influence whether a source is detected. Multi-epoch and broadband time-resolved radio observations will therefore be important for measuring recurrence and rotational modulation and for distinguishing broadband gyrosynchrotron emission from highly polarized, time--frequency-structured coherent emission \citep[e.g.][]{1985ARA&A..23..169D,2006A&ARv..13..229T,2008ApJ...684..644H}. Larger samples from EMU, VAST, and future SKA-pathfinder surveys, combined with homogeneous Gaia and TESS measurements, will help determine whether these sources represent the high-polarization tail of ordinary late-type stellar activity or a distinct population of auroral-like radio emitters.

\begin{acknowledgements}
We thank the anonymous referee for the constructive comments and suggestions which substantially improved this paper. This work was supported by the National SKA Program of China (Grant No. 2025SKA0120103), the National Natural Science Foundation of China (NSFC; Grant No. 12133002), and the National Key R\&D Program of China (Grant Nos. 2021YFA1600401 and 2021YFA1600400). This scientific work uses data obtained from Inyarrimanha Ilgari Bundara, the CSIRO Murchison Radio-astronomy Observatory. We acknowledge the Wajarri Yamaji People as the Traditional Owners and native title holders of the Observatory site. CSIRO’s ASKAP radio telescope is part of the Australia Telescope National Facility and is funded by the Australian Government, with support from the National Collaborative Research Infrastructure Strategy. This work has made use of data from the European Space Agency (ESA) mission Gaia, processed by the Gaia Data Processing and Analysis Consortium (DPAC). Funding for the DPAC has been provided by national institutions, in particular those participating in the Gaia Multilateral Agreement. This work made use of eROSITA data. eROSITA is the soft X-ray instrument aboard SRG, a joint Russian--German science mission supported by Roskosmos, the Russian Academy of Sciences through IKI, and DLR. The eROSITA instrument was developed under the leadership of MPE, with contributions from German partner institutes and support from DLR and the Max Planck Society. We thank ChatGPT for its assistance with English-language editing.

\end{acknowledgements}

\bibliographystyle{aa}
\bibliography{wangszGC}

@ARTICLE{2021A&ARv..29....1K,
       author = {{Kochukhov}, Oleg},
        title = "{Magnetic fields of M dwarfs}",
      journal = {\aapr},
         year = 2021,
        month = dec,
       volume = {29},
       number = {1},
          eid = {1},
        pages = {1},
          doi = {10.1007/s00159-020-00130-3},
archivePrefix = {arXiv},
       eprint = {2011.01781},
 primaryClass = {astro-ph.SR},
       adsurl = {https://ui.adsabs.harvard.edu/abs/2021A&ARv..29....1K}
}

@ARTICLE{1985ARA&A..23..169D,
       author = {{Dulk}, G.~A.},
        title = "{Radio emission from the sun and stars.}",
      journal = {\araa},
         year = 1985,
        month = jan,
       volume = {23},
        pages = {169-224},
          doi = {10.1146/annurev.aa.23.090185.001125},
       adsurl = {https://ui.adsabs.harvard.edu/abs/1985ARA&A..23..169D}
}

@ARTICLE{2002ARA&A..40..217G,
       author = {{G{\"u}del}, Manuel},
        title = "{Stellar Radio Astronomy: Probing Stellar Atmospheres from Protostars to Giants}",
      journal = {\araa},
         year = 2002,
        month = jan,
       volume = {40},
        pages = {217-261},
          doi = {10.1146/annurev.astro.40.060401.093806},
archivePrefix = {arXiv},
       eprint = {astro-ph/0206436},
 primaryClass = {astro-ph},
       adsurl = {https://ui.adsabs.harvard.edu/abs/2002ARA&A..40..217G}
}

@ARTICLE{2006ApJ...653..690H,
       author = {{Hallinan}, G. and {Antonova}, A. and {Doyle}, J.~G. and {Bourke}, S. and {Brisken}, W.~F. and {Golden}, A.},
        title = "{Rotational Modulation of the Radio Emission from the M9 Dwarf TVLM 513-46546: Broadband Coherent Emission at the Substellar Boundary?}",
      journal = {\apj},
         year = 2006,
        month = dec,
       volume = {653},
       number = {1},
        pages = {690-699},
          doi = {10.1086/508678},
archivePrefix = {arXiv},
       eprint = {astro-ph/0608556},
 primaryClass = {astro-ph},
       adsurl = {https://ui.adsabs.harvard.edu/abs/2006ApJ...653..690H}
}

@ARTICLE{2007ApJ...663L..25H,
       author = {{Hallinan}, G. and {Bourke}, S. and {Lane}, C. and {Antonova}, A. and {Zavala}, R.~T. and {Brisken}, W.~F. and {Boyle}, R.~P. and {Vrba}, F.~J. and {Doyle}, J.~G. and {Golden}, A.},
        title = "{Periodic Bursts of Coherent Radio Emission from an Ultracool Dwarf}",
      journal = {\apjl},
         year = 2007,
        month = jul,
       volume = {663},
       number = {1},
        pages = {L25-L28},
          doi = {10.1086/519790},
archivePrefix = {arXiv},
       eprint = {0705.2054},
 primaryClass = {astro-ph},
       adsurl = {https://ui.adsabs.harvard.edu/abs/2007ApJ...663L..25H}
}

@ARTICLE{2008ApJ...684..644H,
       author = {{Hallinan}, G. and {Antonova}, A. and {Doyle}, J.~G. and {Bourke}, S. and {Lane}, C. and {Golden}, A.},
        title = "{Confirmation of the Electron Cyclotron Maser Instability as the Dominant Source of Radio Emission from Very Low Mass Stars and Brown Dwarfs}",
      journal = {\apj},
         year = 2008,
        month = sep,
       volume = {684},
       number = {1},
        pages = {644-653},
          doi = {10.1086/590360},
archivePrefix = {arXiv},
       eprint = {0805.4010},
 primaryClass = {astro-ph},
       adsurl = {https://ui.adsabs.harvard.edu/abs/2008ApJ...684..644H}
}

@ARTICLE{2019ApJ...871..214V,
       author = {{Villadsen}, Jackie and {Hallinan}, Gregg},
        title = "{Ultra-wideband Detection of 22 Coherent Radio Bursts on M Dwarfs}",
      journal = {\apj},
         year = 2019,
        month = feb,
       volume = {871},
       number = {2},
          eid = {214},
        pages = {214},
          doi = {10.3847/1538-4357/aaf88e},
archivePrefix = {arXiv},
       eprint = {1810.00855},
 primaryClass = {astro-ph.SR},
       adsurl = {https://ui.adsabs.harvard.edu/abs/2019ApJ...871..214V}
}

@ARTICLE{2021NatAs...5.1233C,
       author = {{Callingham}, J.~R. and {Vedantham}, H.~K. and {Shimwell}, T.~W. and {Pope}, B.~J.~S. and {Davis}, I.~E. and {Best}, P.~N. and {Hardcastle}, M.~J. and {R{\"o}ttgering}, H.~J.~A. and {Sabater}, J. and {Tasse}, C. and {van Weeren}, R.~J. and {Williams}, W.~L. and {Zarka}, P. and {de Gasperin}, F. and {Drabent}, A.},
        title = "{The population of M dwarfs observed at low radio frequencies}",
      journal = {Nature Astronomy},
         year = 2021,
        month = dec,
       volume = {5},
        pages = {1233-1239},
          doi = {10.1038/s41550-021-01483-0},
archivePrefix = {arXiv},
       eprint = {2110.03713},
 primaryClass = {astro-ph.SR},
       adsurl = {https://ui.adsabs.harvard.edu/abs/2021NatAs...5.1233C}
}

@ARTICLE{2021ApJ...919L..10P,
       author = {{Pope}, Benjamin J.~S. and {Callingham}, Joseph R. and {Feinstein}, Adina D. and {G{\"u}nther}, Maximilian N. and {Vedantham}, Harish K. and {Ansdell}, Megan and {Shimwell}, Timothy W.},
        title = "{The TESS View of LOFAR Radio-emitting Stars}",
      journal = {\apjl},
         year = 2021,
        month = sep,
       volume = {919},
       number = {1},
          eid = {L10},
        pages = {L10},
          doi = {10.3847/2041-8213/ac230c},
archivePrefix = {arXiv},
       eprint = {2110.04759},
 primaryClass = {astro-ph.SR},
       adsurl = {https://ui.adsabs.harvard.edu/abs/2021ApJ...919L..10P}
}

@ARTICLE{2006A&ARv..13..229T,
       author = {{Treumann}, Rudolf A.},
        title = "{The electron-cyclotron maser for astrophysical application}",
      journal = {\aapr},
         year = 2006,
        month = aug,
       volume = {13},
       number = {4},
        pages = {229-315},
          doi = {10.1007/s00159-006-0001-y},
       adsurl = {https://ui.adsabs.harvard.edu/abs/2006A&ARv..13..229T}
}

@ARTICLE{2010AJ....139.2679B,
       author = {{Bochanski}, John J. and {Hawley}, Suzanne L. and {Covey}, Kevin R. and {West}, Andrew A. and {Reid}, I. Neill and {Golimowski}, David A. and {Ivezi{\'c}}, {\v{Z}}eljko},
        title = "{The Luminosity and Mass Functions of Low-mass Stars in the Galactic Disk. II. The Field}",
      journal = {\aj},
         year = 2010,
        month = jun,
       volume = {139},
       number = {6},
        pages = {2679-2699},
          doi = {10.1088/0004-6256/139/6/2679},
archivePrefix = {arXiv},
       eprint = {1004.4002},
 primaryClass = {astro-ph.SR},
       adsurl = {https://ui.adsabs.harvard.edu/abs/2010AJ....139.2679B}
}

@ARTICLE{1993ApJ...405L..63G,
       author = {{Guedel}, Manuel and {Benz}, Arnold O.},
        title = "{X-Ray/Microwave Relation of Different Types of Active Stars}",
      journal = {\apjl},
         year = 1993,
        month = mar,
       volume = {405},
        pages = {L63},
          doi = {10.1086/186766},
       adsurl = {https://ui.adsabs.harvard.edu/abs/1993ApJ...405L..63G}
}

@ARTICLE{2021MNRAS.502.5438P,
       author = {{Pritchard}, Joshua and {Murphy}, Tara and {Zic}, Andrew and {Lynch}, Christene and {Heald}, George and {Kaplan}, David L. and {Anderson}, Craig and {Banfield}, Julie and {Hale}, Catherine and {Hotan}, Aidan and {Lenc}, Emil and {Leung}, James K. and {McConnell}, David and {Moss}, Vanessa A. and {Raja}, Wasim and {Stewart}, Adam J. and {Whiting}, Matthew},
        title = "{A circular polarization survey for radio stars with the Australian SKA Pathfinder}",
      journal = {\mnras},
         year = 2021,
        month = apr,
       volume = {502},
       number = {4},
        pages = {5438-5454},
          doi = {10.1093/mnras/stab299},
archivePrefix = {arXiv},
       eprint = {2102.01801},
 primaryClass = {astro-ph.SR},
       adsurl = {https://ui.adsabs.harvard.edu/abs/2021MNRAS.502.5438P}
}

@ARTICLE{2023A&A...670A.124C,
       author = {{Callingham}, J.~R. and {Shimwell}, T.~W. and {Vedantham}, H.~K. and {Bassa}, C.~G. and {O'Sullivan}, S.~P. and {Yiu}, T.~W.~H. and {Bloot}, S. and {Best}, P.~N. and {Hardcastle}, M.~J. and {Haverkorn}, M. and {Kavanagh}, R.~D. and {Lamy}, L. and {Pope}, B.~J.~S. and {R{\"o}ttgering}, H.~J.~A. and {Schwarz}, D.~J. and {Tasse}, C. and {van Weeren}, R.~J. and {White}, G.~J. and {Zarka}, P. and {Bomans}, D.~J. and {Bonafede}, A. and {Bonato}, M. and {Botteon}, A. and {Bruggen}, M. and {Chy{\.z}y}, K.~T. and {Drabent}, A. and {Emig}, K.~L. and {Gloudemans}, A.~J. and {G{\"u}rkan}, G. and {Hajduk}, M. and {Hoang}, D.~N. and {Hoeft}, M. and {Iacobelli}, M. and {Kadler}, M. and {Kunert-Bajraszewska}, M. and {Mingo}, B. and {Morabito}, L.~K. and {Nair}, D.~G. and {P{\'e}rez-Torres}, M. and {Ray}, T.~P. and {Riseley}, C.~J. and {Rowlinson}, A. and {Shulevski}, A. and {Sweijen}, F. and {Timmerman}, R. and {Vaccari}, M. and {Zheng}, J.},
        title = "{V-LoTSS: The circularly polarised LOFAR Two-metre Sky Survey}",
      journal = {\aap},
         year = 2023,
        month = feb,
       volume = {670},
          eid = {A124},
        pages = {A124},
          doi = {10.1051/0004-6361/202245567},
archivePrefix = {arXiv},
       eprint = {2212.09815},
 primaryClass = {astro-ph.GA},
       adsurl = {https://ui.adsabs.harvard.edu/abs/2023A&A...670A.124C}
}

@ARTICLE{2021PASA...38....9H,
       author = {{Hotan}, A.~W. and {Bunton}, J.~D. and {Chippendale}, A.~P. and {Whiting}, M. and {Tuthill}, J. and {Moss}, V.~A. and {McConnell}, D. and {Amy}, S.~W. and {Huynh}, M.~T. and {Allison}, J.~R. and {Anderson}, C.~S. and {Bannister}, K.~W. and {Bastholm}, E. and {Beresford}, R. and {Bock}, D.~C.-J. and {Bolton}, R. and {Chapman}, J.~M. and {Chow}, K. and {Collier}, J.~D. and {Cooray}, F.~R. and {Cornwell}, T.~J. and {Diamond}, P.~J. and {Edwards}, P.~G. and {Feain}, I.~J. and {Franzen}, T.~M.~O. and {George}, D. and {Gupta}, N. and {Hampson}, G.~A. and {Harvey-Smith}, L. and {Hayman}, D.~B. and {Heywood}, I. and {Jacka}, C. and {Jackson}, C.~A. and {Jackson}, S. and {Jeganathan}, K. and {Johnston}, S. and {Kesteven}, M. and {Kleiner}, D. and {Koribalski}, B.~S. and {Lee-Waddell}, K. and {Lenc}, E. and {Lensson}, E.~S. and {Mackay}, S. and {Mahony}, E.~K. and {McClure-Griffiths}, N.~M. and {McConigley}, R. and {Mirtschin}, P. and {Ng}, A.~K. and {Norris}, R.~P. and {Pearce}, S.~E. and {Phillips}, C. and {Pilawa}, M.~A. and {Raja}, W. and {Reynolds}, J.~E. and {Roberts}, P. and {Roxby}, D.~N. and {Sadler}, E.~M. and {Shields}, M. and {Schinckel}, A.~E.~T. and {Serra}, P. and {Shaw}, R.~D. and {Sweetnam}, T. and {Troup}, E.~R. and {Tzioumis}, A. and {Voronkov}, M.~A. and {Westmeier}, T.},
        title = "{Australian square kilometre array pathfinder: I. system description}",
      journal = {\pasa},
         year = 2021,
        month = mar,
       volume = {38},
          eid = {e009},
        pages = {e009},
          doi = {10.1017/pasa.2021.1},
archivePrefix = {arXiv},
       eprint = {2102.01870},
 primaryClass = {astro-ph.IM},
       adsurl = {https://ui.adsabs.harvard.edu/abs/2021PASA...38....9H}
}

@ARTICLE{1969ApJ...155L..71K,
       author = {{Kellermann}, K.~I. and {Pauliny-Toth}, I.~I.~K.},
        title = "{The Spectra of Opaque Radio Sources}",
      journal = {\apjl},
         year = 1969,
        month = feb,
       volume = {155},
        pages = {L71},
          doi = {10.1086/180305},
       adsurl = {https://ui.adsabs.harvard.edu/abs/1969ApJ...155L..71K}
}

@ARTICLE{2021PASA...38...46N,
       author = {{Norris}, Ray P. and {Marvil}, Joshua and {Collier}, J.~D. and {Kapi{\'n}ska}, Anna D. and {O'Brien}, Andrew N. and {Rudnick}, L. and {Andernach}, Heinz and {Asorey}, Jacobo and {Brown}, Michael J.~I. and {Br{\"u}ggen}, Marcus and {Crawford}, Evan and {English}, Jayanne and {Rahman}, Syed Faisal ur and {Filipovi{\'c}}, Miroslav D. and {Gordon}, Yjan and {G{\"u}rkan}, G{\"u}lay and {Hale}, Catherine and {Hopkins}, Andrew M. and {Huynh}, Minh T. and {HyeongHan}, Kim and {James Jee}, M. and {Koribalski}, B{\"a}rbel S. and {Lenc}, Emil and {Luken}, Kieran and {Parkinson}, David and {Prandoni}, Isabella and {Raja}, Wasim and {Reiprich}, Thomas H. and {Riseley}, Christopher J. and {Shabala}, Stanislav S. and {Sheil}, Jaimie R. and {Vernstrom}, Tessa and {Whiting}, Matthew T. and {Allison}, James R. and {Anderson}, C.~S. and {Ball}, Lewis and {Bell}, Martin and {Bunton}, John and {Galvin}, T.~J. and {Gupta}, Neeraj and {Hotan}, Aidan and {Jacka}, Colin and {Macgregor}, Peter J. and {Mahony}, Elizabeth K. and {Maio}, Umberto and {Moss}, Vanessa and {Pandey-Pommier}, M. and {Voronkov}, Maxim A.},
        title = "{The Evolutionary Map of the Universe pilot survey}",
      journal = {\pasa},
         year = 2021,
        month = sep,
       volume = {38},
          eid = {e046},
        pages = {e046},
          doi = {10.1017/pasa.2021.42},
archivePrefix = {arXiv},
       eprint = {2108.00569},
 primaryClass = {astro-ph.CO},
       adsurl = {https://ui.adsabs.harvard.edu/abs/2021PASA...38...46N}
}

@ARTICLE{2024ARA&A..62..593H,
       author = {{Henry}, Todd J. and {Jao}, Wei-Chun},
        title = "{The Character of M Dwarfs}",
      journal = {\araa},
         year = 2024,
        month = sep,
       volume = {62},
       number = {1},
        pages = {593-633},
          doi = {10.1146/annurev-astro-052722-102740},
       adsurl = {https://ui.adsabs.harvard.edu/abs/2024ARA&A..62..593H}
}

@ARTICLE{1998MNRAS.301..235G,
       author = {{Gould}, D.~M. and {Lyne}, A.~G.},
        title = "{Multifrequency polarimetry of 300 radio pulsars}",
      journal = {\mnras},
         year = 1998,
        month = nov,
       volume = {301},
       number = {1},
        pages = {235-260},
          doi = {10.1046/j.1365-8711.1998.02018.x},
       adsurl = {https://ui.adsabs.harvard.edu/abs/1998MNRAS.301..235G}
}

@ARTICLE{1998MNRAS.300..373H,
       author = {{Han}, J.~L. and {Manchester}, R.~N. and {Xu}, R.~X. and {Qiao}, G.~J.},
        title = "{Circular polarization in pulsar integrated profiles}",
      journal = {\mnras},
         year = 1998,
        month = oct,
       volume = {300},
       number = {2},
        pages = {373-387},
          doi = {10.1046/j.1365-8711.1998.01869.x},
archivePrefix = {arXiv},
       eprint = {astro-ph/9806021},
 primaryClass = {astro-ph},
       adsurl = {https://ui.adsabs.harvard.edu/abs/1998MNRAS.300..373H}
}

@ARTICLE{2021A&A...649A...6G,
       author = {{Gaia Collaboration} and {Smart}, R.~L. and {Sarro}, L.~M. and {Rybizki}, J. and {Reyl{\'e}}, C. and {Robin}, A.~C. and {Hambly}, N.~C. and {Abbas}, U. and {Barstow}, M.~A. and {de Bruijne}, J.~H.~J. and {Bucciarelli}, B. and {Carrasco}, J.~M. and {Cooper}, W.~J. and {Hodgkin}, S.~T. and {Masana}, E. and {Michalik}, D. and {Sahlmann}, J. and {Sozzetti}, A. and {Brown}, A.~G.~A. and {Vallenari}, A. and {Prusti}, T. and {Babusiaux}, C. and {Biermann}, M. and {Creevey}, O.~L. and {Evans}, D.~W. and {Eyer}, L. and {Hutton}, A. and {Jansen}, F. and {Jordi}, C. and {Klioner}, S.~A. and {Lammers}, U. and {Lindegren}, L. and {Luri}, X. and {Mignard}, F. and {Panem}, C. and {Pourbaix}, D. and {Randich}, S. and {Sartoretti}, P. and {Soubiran}, C. and {Walton}, N.~A. and {Arenou}, F. and {Bailer-Jones}, C.~A.~L. and {Bastian}, U. and {Cropper}, M. and {Drimmel}, R. and {Katz}, D. and {Lattanzi}, M.~G. and {van Leeuwen}, F. and {Bakker}, J. and {Casta{\~n}eda}, J. and {De Angeli}, F. and {Ducourant}, C. and {Fabricius}, C. and {Fouesneau}, M. and {Fr{\'e}mat}, Y. and {Guerra}, R. and {Guerrier}, A. and {Guiraud}, J. and {Jean-Antoine Piccolo}, A. and {Messineo}, R. and {Mowlavi}, N. and {Nicolas}, C. and {Nienartowicz}, K. and {Pailler}, F. and {Panuzzo}, P. and {Riclet}, F. and {Roux}, W. and {Seabroke}, G.~M. and {Sordo}, R. and {Tanga}, P. and {Th{\'e}venin}, F. and {Gracia-Abril}, G. and {Portell}, J. and {Teyssier}, D. and {Altmann}, M. and {Andrae}, R. and {Bellas-Velidis}, I. and {Benson}, K. and {Berthier}, J. and {Blomme}, R. and {Brugaletta}, E. and {Burgess}, P.~W. and {Busso}, G. and {Carry}, B. and {Cellino}, A. and {Cheek}, N. and {Clementini}, G. and {Damerdji}, Y. and {Davidson}, M. and {Delchambre}, L. and {Dell'Oro}, A. and {Fern{\'a}ndez-Hern{\'a}ndez}, J. and {Galluccio}, L. and {Garc{\'\i}a-Lario}, P. and {Garcia-Reinaldos}, M. and {Gonz{\'a}lez-N{\'u}{\~n}ez}, J. and {Gosset}, E. and {Haigron}, R. and {Halbwachs}, J.-L. and {Harrison}, D.~L. and {Hatzidimitriou}, D. and {Heiter}, U. and {Hern{\'a}ndez}, J. and {Hestroffer}, D. and {Holl}, B. and {Jan{\ss}en}, K. and {Jevardat de Fombelle}, G. and {Jordan}, S. and {Krone-Martins}, A. and {Lanzafame}, A.~C. and {L{\"o}ffler}, W. and {Lorca}, A. and {Manteiga}, M. and {Marchal}, O. and {Marrese}, P.~M. and {Moitinho}, A. and {Mora}, A. and {Muinonen}, K. and {Osborne}, P. and {Pancino}, E. and {Pauwels}, T. and {Recio-Blanco}, A. and {Richards}, P.~J. and {Riello}, M. and {Rimoldini}, L. and {Roegiers}, T. and {Siopis}, C. and {Smith}, M. and {Ulla}, A. and {Utrilla}, E. and {van Leeuwen}, M. and {van Reeven}, W. and {Abreu Aramburu}, A. and {Accart}, S. and {Aerts}, C. and {Aguado}, J.~J. and {Ajaj}, M. and {Altavilla}, G. and {{\'A}lvarez}, M.~A. and {{\'A}lvarez Cid-Fuentes}, J. and {Alves}, J. and {Anderson}, R.~I. and {Anglada Varela}, E. and {Antoja}, T. and {Audard}, M. and {Baines}, D. and {Baker}, S.~G. and {Balaguer-N{\'u}{\~n}ez}, L. and {Balbinot}, E. and {Balog}, Z. and {Barache}, C. and {Barbato}, D. and {Barros}, M. and {Bartolom{\'e}}, S. and {Bassilana}, J.-L. and {Bauchet}, N. and {Baudesson-Stella}, A. and {Becciani}, U. and {Bellazzini}, M. and {Bernet}, M. and {Bertone}, S. and {Bianchi}, L. and {Blanco-Cuaresma}, S. and {Boch}, T. and {Bombrun}, A. and {Bossini}, D. and {Bouquillon}, S. and {Bragaglia}, A. and {Bramante}, L. and {Breedt}, E. and {Bressan}, A. and {Brouillet}, N. and {Burlacu}, A. and {Busonero}, D. and {Butkevich}, A.~G. and {Buzzi}, R. and {Caffau}, E. and {Cancelliere}, R. and {C{\'a}novas}, H. and {Cantat-Gaudin}, T. and {Carballo}, R. and {Carlucci}, T. and {Carnerero}, M.~I. and {Casamiquela}, L. and {Castellani}, M. and {Castro-Ginard}, A. and {Castro Sampol}, P. and {Chaoul}, L. and {Charlot}, P. and {Chemin}, L. and {Chiavassa}, A. and {Cioni}, M.-R.~L. and {Comoretto}, G. and {Cornez}, T. and {Cowell}, S. and {Crifo}, F. and {Crosta}, M. and {Crowley}, C. and {Dafonte}, C. and {Dapergolas}, A.},
        title = "{Gaia Early Data Release 3. The Gaia Catalogue of Nearby Stars}",
      journal = {\aap},
         year = 2021,
        month = may,
       volume = {649},
          eid = {A6},
        pages = {A6},
          doi = {10.1051/0004-6361/202039498},
archivePrefix = {arXiv},
       eprint = {2012.02061},
 primaryClass = {astro-ph.SR},
       adsurl = {https://ui.adsabs.harvard.edu/abs/2021A&A...649A...6G}
}

@ARTICLE{2013ApJS..208....9P,
       author = {{Pecaut}, Mark J. and {Mamajek}, Eric E.},
        title = "{Intrinsic Colors, Temperatures, and Bolometric Corrections of Pre-main-sequence Stars}",
      journal = {\apjs},
         year = 2013,
        month = sep,
       volume = {208},
       number = {1},
          eid = {9},
        pages = {9},
          doi = {10.1088/0067-0049/208/1/9},
archivePrefix = {arXiv},
       eprint = {1307.2657},
 primaryClass = {astro-ph.SR},
       adsurl = {https://ui.adsabs.harvard.edu/abs/2013ApJS..208....9P}
}

@ARTICLE{1994A&A...285..621B,
       author = {{Benz}, A.~O. and {Guedel}, M.},
        title = "{X-ray/microwave ratio of flares and coronae}",
      journal = {\aap},
         year = 1994,
        month = may,
       volume = {285},
        pages = {621-630},
       adsurl = {https://ui.adsabs.harvard.edu/abs/1994A&A...285..621B}
}

@ARTICLE{2001Natur.410..338B,
       author = {{Berger}, E. and {Ball}, S. and {Becker}, K.~M. and {Clarke}, M. and {Frail}, D.~A. and {Fukuda}, T.~A. and {Hoffman}, I.~M. and {Mellon}, R. and {Momjian}, E. and {Murphy}, N.~W. and {Teng}, S.~H. and {Woodruff}, T. and {Zauderer}, B.~A. and {Zavala}, R.~T.},
        title = "{Discovery of radio emission from the brown dwarf LP944-20}",
      journal = {\nat},
         year = 2001,
        month = mar,
       volume = {410},
       number = {6826},
        pages = {338-340},
          doi = {10.1038/35066514},
archivePrefix = {arXiv},
       eprint = {astro-ph/0102301},
 primaryClass = {astro-ph},
       adsurl = {https://ui.adsabs.harvard.edu/abs/2001Natur.410..338B}
}

@ARTICLE{2009IEEEP..97.1507D,
       author = {{DeBoer}, D.~R. and {Gough}, R.~G. and {Bunton}, J.~D. and {Cornwell}, T.~J. and {Beresford}, R.~J. and {Johnston}, S. and {Feain}, I.~J. and {Schinckel}, A.~E. and {Jackson}, C.~A. and {Kesteven}, M.~J. and {Chippendale}, A. and {Hampson}, G.~A. and {O'Sullivan}, J.~D. and {Hay}, S.~G. and {Jacka}, C.~E. and {Sweetnam}, T.~W. and {Storey}, M.~C. and {Ball}, L. and {Boyle}, B.~J.},
        title = "{Australian SKA Pathfinder: A High-Dynamic Range Wide-Field of View Survey Telescope}",
      journal = {IEEE Proceedings},
         year = 2009,
        month = aug,
       volume = {97},
       number = {8},
        pages = {1507-1521},
          doi = {10.1109/JPROC.2009.2016516},
       adsurl = {https://ui.adsabs.harvard.edu/abs/2009IEEEP..97.1507D}
}

@ARTICLE{2025Natur.647..603C,
       author = {{Callingham}, J.~R. and {Tasse}, C. and {Keers}, R. and {Kavanagh}, R.~D. and {Vedantham}, H.~K. and {Zarka}, P. and {Bellotti}, S. and {Cristofari}, P.~I. and {Bloot}, S. and {Konijn}, D.~C. and {Hardcastle}, M.~J. and {Lamy}, L. and {Pass}, E.~K. and {Pope}, B.~J.~S. and {Reid}, H. and {R{\"o}ttgering}, H.~J.~A. and {Shimwell}, T.~W. and {Zucca}, P.},
        title = "{Radio burst from a stellar coronal mass ejection}",
      journal = {\nat},
         year = 2025,
        month = nov,
       volume = {647},
       number = {8090},
        pages = {603-607},
          doi = {10.1038/s41586-025-09715-3},
archivePrefix = {arXiv},
       eprint = {2511.09289},
 primaryClass = {astro-ph.SR},
       adsurl = {https://ui.adsabs.harvard.edu/abs/2025Natur.647..603C}
}

@ARTICLE{2018MNRAS.479.2351W,
       author = {{Wright}, Nicholas J. and {Newton}, Elisabeth R. and {Williams}, Peter K.~G. and {Drake}, Jeremy J. and {Yadav}, Rakesh K.},
        title = "{The stellar rotation-activity relationship in fully convective M dwarfs}",
      journal = {\mnras},
         year = 2018,
        month = sep,
       volume = {479},
       number = {2},
        pages = {2351-2360},
          doi = {10.1093/mnras/sty1670},
archivePrefix = {arXiv},
       eprint = {1807.03304},
 primaryClass = {astro-ph.SR},
       adsurl = {https://ui.adsabs.harvard.edu/abs/2018MNRAS.479.2351W}
}

@ARTICLE{1984ApJ...279..763N,
       author = {{Noyes}, R.~W. and {Hartmann}, L.~W. and {Baliunas}, S.~L. and {Duncan}, D.~K. and {Vaughan}, A.~H.},
        title = "{Rotation, convection, and magnetic activity in lower main-sequence stars.}",
      journal = {\apj},
         year = 1984,
        month = apr,
       volume = {279},
        pages = {763-777},
          doi = {10.1086/161945},
       adsurl = {https://ui.adsabs.harvard.edu/abs/1984ApJ...279..763N}
}

@ARTICLE{2011ApJ...743...48W,
       author = {{Wright}, Nicholas J. and {Drake}, Jeremy J. and {Mamajek}, Eric E. and {Henry}, Gregory W.},
        title = "{The Stellar-activity-Rotation Relationship and the Evolution of Stellar Dynamos}",
      journal = {\apj},
         year = 2011,
        month = dec,
       volume = {743},
       number = {1},
          eid = {48},
        pages = {48},
          doi = {10.1088/0004-637X/743/1/48},
archivePrefix = {arXiv},
       eprint = {1109.4634},
 primaryClass = {astro-ph.SR},
       adsurl = {https://ui.adsabs.harvard.edu/abs/2011ApJ...743...48W}
}

@ARTICLE{2012ApJ...746...23M,
       author = {{McLean}, M. and {Berger}, E. and {Reiners}, A.},
        title = "{The Radio Activity-Rotation Relation of Ultracool Dwarfs}",
      journal = {\apj},
         year = 2012,
        month = feb,
       volume = {746},
       number = {1},
          eid = {23},
        pages = {23},
          doi = {10.1088/0004-637X/746/1/23},
archivePrefix = {arXiv},
       eprint = {1108.0415},
 primaryClass = {astro-ph.SR},
       adsurl = {https://ui.adsabs.harvard.edu/abs/2012ApJ...746...23M}
}

@ARTICLE{1980SSRv...26....3M,
       author = {{Melrose}, D.~B.},
        title = "{The Emission Mechanisms for Solar Radio Bursts}",
      journal = {\ssr},
         year = 1980,
        month = may,
       volume = {26},
       number = {1},
        pages = {3-38},
          doi = {10.1007/BF00212597},
       adsurl = {https://ui.adsabs.harvard.edu/abs/1980SSRv...26....3M}
}

@ARTICLE{2018MNRAS.478.2835L,
       author = {{Lenc}, Emil and {Murphy}, Tara and {Lynch}, C.~R. and {Kaplan}, D.~L. and {Zhang}, S.~N.},
        title = "{An all-sky survey of circular polarization at 200 MHz}",
      journal = {\mnras},
         year = 2018,
        month = aug,
       volume = {478},
       number = {2},
        pages = {2835-2849},
          doi = {10.1093/mnras/sty1304},
archivePrefix = {arXiv},
       eprint = {1805.05482},
 primaryClass = {astro-ph.GA},
       adsurl = {https://ui.adsabs.harvard.edu/abs/2018MNRAS.478.2835L}
}

@ARTICLE{2026ApJ..1003L..48W,
       author = {{Wang}, Shouzhi and {Jiang}, Biwei and {Huang}, Qichen and {Huang}, Shaoteng and {Nie}, Jundan},
        title = "{Rotationally Modulated Highly Circularly Polarized Radio Pulses from the Rapidly Rotating M Dwarf ASKAP J181335{\ensuremath{-}}604720}",
      journal = {\apjl},
         year = 2026,
        month = jun,
       volume = {1003},
       number = {2},
          eid = {L48},
        pages = {L48},
          doi = {10.3847/2041-8213/ae6ef6},
archivePrefix = {arXiv},
       eprint = {2605.15587},
 primaryClass = {astro-ph.SR},
       adsurl = {https://ui.adsabs.harvard.edu/abs/2026ApJ..1003L..48W}
}

@ARTICLE{2024ApJ...977...50H,
       author = {{Huang}, Qichen and {Jiang}, Biwei and {Zhang}, Zehao and {Zijlstra}, Albert},
        title = "{Searching for Radio Late-type Dwarf Stars in the GLEAM-X DR1 Catalog}",
      journal = {\apj},
         year = 2024,
        month = dec,
       volume = {977},
       number = {1},
          eid = {50},
        pages = {50},
          doi = {10.3847/1538-4357/ad8b25},
archivePrefix = {arXiv},
       eprint = {2410.21752},
 primaryClass = {astro-ph.SR},
       adsurl = {https://ui.adsabs.harvard.edu/abs/2024ApJ...977...50H}
}

@ARTICLE{1997A&A...327.1039C,
       author = {{Chabrier}, Gilles and {Baraffe}, Isabelle},
        title = "{Structure and evolution of low-mass stars}",
      journal = {\aap},
         year = 1997,
        month = nov,
       volume = {327},
        pages = {1039-1053},
          doi = {10.48550/arXiv.astro-ph/9704118},
archivePrefix = {arXiv},
       eprint = {astro-ph/9704118},
 primaryClass = {astro-ph},
       adsurl = {https://ui.adsabs.harvard.edu/abs/1997A&A...327.1039C}
}

@ARTICLE{2008MNRAS.390..567M,
       author = {{Morin}, J. and {Donati}, J.-F. and {Petit}, P. and {Delfosse}, X. and {Forveille}, T. and {Albert}, L. and {Auri{\`e}re}, M. and {Cabanac}, R. and {Dintrans}, B. and {Fares}, R. and {Gastine}, T. and {Jardine}, M.~M. and {Ligni{\`e}res}, F. and {Paletou}, F. and {Ramirez Velez}, J.~C. and {Th{\'e}ado}, S.},
        title = "{Large-scale magnetic topologies of mid M dwarfs}",
      journal = {\mnras},
         year = 2008,
        month = oct,
       volume = {390},
       number = {2},
        pages = {567-581},
          doi = {10.1111/j.1365-2966.2008.13809.x},
archivePrefix = {arXiv},
       eprint = {0808.1423},
 primaryClass = {astro-ph},
       adsurl = {https://ui.adsabs.harvard.edu/abs/2008MNRAS.390..567M}
}

@ARTICLE{2022A&A...662A..41R,
       author = {{Reiners}, A. and {Shulyak}, D. and {K{\"a}pyl{\"a}}, P.~J. and {Ribas}, I. and {Nagel}, E. and {Zechmeister}, M. and {Caballero}, J.~A. and {Shan}, Y. and {Fuhrmeister}, B. and {Quirrenbach}, A. and {Amado}, P.~J. and {Montes}, D. and {Jeffers}, S.~V. and {Azzaro}, M. and {B{\'e}jar}, V.~J.~S. and {Chaturvedi}, P. and {Henning}, Th. and {K{\"u}rster}, M. and {Pall{\'e}}, E.},
        title = "{Magnetism, rotation, and nonthermal emission in cool stars. Average magnetic field measurements in 292 M dwarfs}",
      journal = {\aap},
         year = 2022,
        month = jun,
       volume = {662},
          eid = {A41},
        pages = {A41},
          doi = {10.1051/0004-6361/202243251},
archivePrefix = {arXiv},
       eprint = {2204.00342},
 primaryClass = {astro-ph.SR},
       adsurl = {https://ui.adsabs.harvard.edu/abs/2022A&A...662A..41R}
}

@ARTICLE{2025ApJ...992...97H,
       author = {{Huang}, Qichen and {Jiang}, Biwei},
        title = "{The Frequency-independent Radio Luminosity─Orbital/Rotational Period Relation of RS CVn Stars}",
      journal = {\apj},
         year = 2025,
        month = oct,
       volume = {992},
       number = {1},
          eid = {97},
        pages = {97},
          doi = {10.3847/1538-4357/ae003c},
archivePrefix = {arXiv},
       eprint = {2508.20393},
 primaryClass = {astro-ph.SR},
       adsurl = {https://ui.adsabs.harvard.edu/abs/2025ApJ...992...97H}
}

@ARTICLE{2012MNRAS.422.1812H,
       author = {{Hancock}, P.~J. and {Murphy}, T. and {Gaensler}, B.~M. and {Hopkins}, A. and {Curran}, J.~R.},
        title = "{Compact continuum source finding for next generation radio surveys}",
      journal = {\mnras},
         year = 2012,
        month = may,
       volume = {422},
       number = {2},
        pages = {1812-1824},
          doi = {10.1111/j.1365-2966.2012.20768.x},
archivePrefix = {arXiv},
       eprint = {1202.4500},
 primaryClass = {astro-ph.IM},
       adsurl = {https://ui.adsabs.harvard.edu/abs/2012MNRAS.422.1812H}
}

@ARTICLE{2018PASA...35...11H,
       author = {{Hancock}, Paul J. and {Trott}, Cathryn M. and {Hurley-Walker}, Natasha},
        title = "{Source Finding in the Era of the SKA (Precursors): Aegean 2.0}",
      journal = {\pasa},
         year = 2018,
        month = mar,
       volume = {35},
          eid = {e011},
        pages = {e011},
          doi = {10.1017/pasa.2018.3},
archivePrefix = {arXiv},
       eprint = {1801.05548},
 primaryClass = {astro-ph.IM},
       adsurl = {https://ui.adsabs.harvard.edu/abs/2018PASA...35...11H}
}

@ARTICLE{2022MNRAS.516.5972W,
       author = {{Wang}, Ziteng and {Murphy}, Tara and {Kaplan}, David L. and {Bannister}, Keith W. and {Lenc}, Emil and {Leung}, James K. and {O'Brien}, Andrew and {Pintaldi}, Sergio and {Pritchard}, Joshua and {Stewart}, Adam J. and {Zic}, Andrew},
        title = "{A pilot ASKAP survey for radio transients towards the Galactic Centre}",
      journal = {\mnras},
         year = 2022,
        month = nov,
       volume = {516},
       number = {4},
        pages = {5972-5988},
          doi = {10.1093/mnras/stac2542},
archivePrefix = {arXiv},
       eprint = {2209.02352},
 primaryClass = {astro-ph.HE},
       adsurl = {https://ui.adsabs.harvard.edu/abs/2022MNRAS.516.5972W}
}

@ARTICLE{2024PASA...41...84D,
       author = {{Driessen}, Laura Nicole and {Pritchard}, Joshua and {Murphy}, Tara and {Heald}, George and {Robrade}, Jan and {Das}, Barnali and {Duchesne}, Stefan William and {Kaplan}, David L. and {Lenc}, Emil and {Lynch}, Christene R. and {Mitchell-Bolton}, Jackson and {Pope}, Benjamin J.~S. and {Rose}, Kovi and {Stelzer}, Beate and {Wang}, Yuanming and {Zic}, Andrew},
        title = "{The Sydney Radio Star Catalogue: Properties of radio stars at megahertz to gigahertz frequencies}",
      journal = {\pasa},
         year = 2024,
        month = nov,
       volume = {41},
          eid = {e084},
        pages = {e084},
          doi = {10.1017/pasa.2024.72},
archivePrefix = {arXiv},
       eprint = {2404.07418},
 primaryClass = {astro-ph.SR},
       adsurl = {https://ui.adsabs.harvard.edu/abs/2024PASA...41...84D}
}

@ARTICLE{2022ApJ...926L..30V,
       author = {{Vedantham}, H.~K. and {Callingham}, J.~R. and {Shimwell}, T.~W. and {Benz}, A.~O. and {Hajduk}, M. and {Ray}, T.~P. and {Tasse}, C. and {Drabent}, A.},
        title = "{Peculiar Radio-X-Ray Relationship in Active Stars}",
      journal = {\apjl},
         year = 2022,
        month = feb,
       volume = {926},
       number = {2},
          eid = {L30},
        pages = {L30},
          doi = {10.3847/2041-8213/ac5115},
archivePrefix = {arXiv},
       eprint = {2201.12203},
 primaryClass = {astro-ph.SR},
       adsurl = {https://ui.adsabs.harvard.edu/abs/2022ApJ...926L..30V}
}

@ARTICLE{2026A&A...707A.193E,
       author = {{Egbo}, O.~D. and {Groot}, P.~J. and {Buckley}, D.~A.~H. and {Robrade}, J. and {Schwope}, A.~D. and {Freund}, S. and {Schneider}, P.~C. and {Stelzer}, B.},
        title = "{X-ray counterparts to stellar MeerKAT Galactic-plane compact radio sources}",
      journal = {\aap},
         year = 2026,
        month = mar,
       volume = {707},
          eid = {A193},
        pages = {A193},
          doi = {10.1051/0004-6361/202556983},
archivePrefix = {arXiv},
       eprint = {2602.02054},
 primaryClass = {astro-ph.SR},
       adsurl = {https://ui.adsabs.harvard.edu/abs/2026A&A...707A.193E}
}

@ARTICLE{2024A&A...684A...3Y,
       author = {{Yiu}, T.~W.~H. and {Vedantham}, H.~K. and {Callingham}, J.~R. and {G{\"u}nther}, M.~N.},
        title = "{Radio emission as a stellar activity indicator}",
      journal = {\aap},
         year = 2024,
        month = apr,
       volume = {684},
          eid = {A3},
        pages = {A3},
          doi = {10.1051/0004-6361/202347657},
archivePrefix = {arXiv},
       eprint = {2312.07162},
 primaryClass = {astro-ph.SR},
       adsurl = {https://ui.adsabs.harvard.edu/abs/2024A&A...684A...3Y}
}

@ARTICLE{2011A&A...532A..10M,
       author = {{Messina}, S. and {Desidera}, S. and {Lanzafame}, A.~C. and {Turatto}, M. and {Guinan}, E.~F.},
        title = "{RACE-OC project: rotation and variability in the {\ensuremath{\in}} Chamaeleontis, Octans, and Argus stellar associations}",
      journal = {\aap},
         year = 2011,
        month = aug,
       volume = {532},
          eid = {A10},
        pages = {A10},
          doi = {10.1051/0004-6361/201016116},
archivePrefix = {arXiv},
       eprint = {1104.2986},
 primaryClass = {astro-ph.SR},
       adsurl = {https://ui.adsabs.harvard.edu/abs/2011A&A...532A..10M}
}

@ARTICLE{2009A&A...508..833D,
       author = {{da Silva}, L. and {Torres}, C.~A.~O. and {de La Reza}, R. and {Quast}, G.~R. and {Melo}, C.~H.~F. and {Sterzik}, M.~F.},
        title = "{Search for associations containing young stars (SACY). III. Ages and Li abundances}",
      journal = {\aap},
         year = 2009,
        month = dec,
       volume = {508},
       number = {2},
        pages = {833-839},
          doi = {10.1051/0004-6361/200911736},
archivePrefix = {arXiv},
       eprint = {0909.0677},
 primaryClass = {astro-ph.SR},
       adsurl = {https://ui.adsabs.harvard.edu/abs/2009A&A...508..833D}
}

@ARTICLE{2004A&A...424..727P,
       author = {{Pourbaix}, D. and {Tokovinin}, A.~A. and {Batten}, A.~H. and {Fekel}, F.~C. and {Hartkopf}, W.~I. and {Levato}, H. and {Morrell}, N.~I. and {Torres}, G. and {Udry}, S.},
        title = "{S$_{B$^{9}$}$: The ninth catalogue of spectroscopic binary orbits}",
      journal = {\aap},
         year = 2004,
        month = sep,
       volume = {424},
        pages = {727-732},
          doi = {10.1051/0004-6361:20041213},
archivePrefix = {arXiv},
       eprint = {astro-ph/0406573},
 primaryClass = {astro-ph},
       adsurl = {https://ui.adsabs.harvard.edu/abs/2004A&A...424..727P}
}

@ARTICLE{2004MNRAS.352..975S,
       author = {{Skuljan}, Jovan and {Ramm}, David J. and {Hearnshaw}, John B.},
        title = "{Accurate orbital parameters for the bright southern spectroscopic binary {\ensuremath{\zeta}} Trianguli Australis - an interesting case of a near-circular orbit}",
      journal = {\mnras},
         year = 2004,
        month = aug,
       volume = {352},
       number = {3},
        pages = {975-983},
          doi = {10.1111/j.1365-2966.2004.07988.x},
       adsurl = {https://ui.adsabs.harvard.edu/abs/2004MNRAS.352..975S}
}

@ARTICLE{2025AJ....170..143T,
       author = {{Tokovinin}, Andrei},
        title = "{Spectroscopic Orbits of Subsystems in Multiple Stars. XI}",
      journal = {\aj},
         year = 2025,
        month = sep,
       volume = {170},
       number = {3},
          eid = {143},
        pages = {143},
          doi = {10.3847/1538-3881/adee23},
archivePrefix = {arXiv},
       eprint = {2507.07233},
 primaryClass = {astro-ph.SR},
       adsurl = {https://ui.adsabs.harvard.edu/abs/2025AJ....170..143T}
}

@ARTICLE{2017ARep...61...80S,
       author = {{Samus'}, N.~N. and {Kazarovets}, E.~V. and {Durlevich}, O.~V. and {Kireeva}, N.~N. and {Pastukhova}, E.~N.},
        title = "{General catalogue of variable stars: Version GCVS 5.1}",
      journal = {Astronomy Reports},
         year = 2017,
        month = jan,
       volume = {61},
       number = {1},
        pages = {80-88},
          doi = {10.1134/S1063772917010085},
       adsurl = {https://ui.adsabs.harvard.edu/abs/2017ARep...61...80S}
}

@ARTICLE{2012AcA....62...67K,
       author = {{Kiraga}, M.},
        title = "{ASAS Photometry of ROSAT Sources. I. Periodic Variable Stars Coincident with Bright Sources from the ROSAT All Sky Survey}",
      journal = {\actaa},
         year = 2012,
        month = mar,
       volume = {62},
       number = {1},
        pages = {67-95},
          doi = {10.48550/arXiv.1204.3825},
archivePrefix = {arXiv},
       eprint = {1204.3825},
 primaryClass = {astro-ph.SR},
       adsurl = {https://ui.adsabs.harvard.edu/abs/2012AcA....62...67K}
}

@ARTICLE{2018MNRAS.474.4956F,
       author = {{Folsom}, C.~P. and {Bouvier}, J. and {Petit}, P. and {L{\`e}bre}, A. and {Amard}, L. and {Palacios}, A. and {Morin}, J. and {Donati}, J.-F. and {Vidotto}, A.~A.},
        title = "{The evolution of surface magnetic fields in young solar-type stars II: the early main sequence (250-650 Myr)}",
      journal = {\mnras},
         year = 2018,
        month = mar,
       volume = {474},
       number = {4},
        pages = {4956-4987},
          doi = {10.1093/mnras/stx3021},
archivePrefix = {arXiv},
       eprint = {1711.08636},
 primaryClass = {astro-ph.SR},
       adsurl = {https://ui.adsabs.harvard.edu/abs/2018MNRAS.474.4956F}
}

@ARTICLE{2015A&A...580A..88E,
       author = {{Elliott}, P. and {Hu{\'e}lamo}, N. and {Bouy}, H. and {Bayo}, A. and {Melo}, C.~H.~F. and {Torres}, C.~A.~O. and {Sterzik}, M.~F. and {Quast}, G.~R. and {Chauvin}, G. and {Barrado}, D.},
        title = "{Search for associations containing young stars (SACY). VI. Is multiplicity universal? Stellar multiplicity in the range 3-1000 au from adaptive-optics observations}",
      journal = {\aap},
         year = 2015,
        month = aug,
       volume = {580},
          eid = {A88},
        pages = {A88},
          doi = {10.1051/0004-6361/201525794},
archivePrefix = {arXiv},
       eprint = {1505.07837},
 primaryClass = {astro-ph.SR},
       adsurl = {https://ui.adsabs.harvard.edu/abs/2015A&A...580A..88E}
}

@ARTICLE{2021ApJ...916L..11Z,
       author = {{Zhang}, Zhoujian and {Liu}, Michael C. and {Claytor}, Zachary R. and {Best}, William M.~J. and {Dupuy}, Trent J. and {Siverd}, Robert J.},
        title = "{The Second Discovery from the COCONUTS Program: A Cold Wide-orbit Exoplanet around a Young Field M Dwarf at 10.9 pc}",
      journal = {\apjl},
         year = 2021,
        month = aug,
       volume = {916},
       number = {2},
          eid = {L11},
        pages = {L11},
          doi = {10.3847/2041-8213/ac1123},
archivePrefix = {arXiv},
       eprint = {2107.02805},
 primaryClass = {astro-ph.EP},
       adsurl = {https://ui.adsabs.harvard.edu/abs/2021ApJ...916L..11Z}
}

@ARTICLE{2011PASA...28..128C,
       author = {{Cameron}, Ewan},
        title = "{On the Estimation of Confidence Intervals for Binomial Population Proportions in Astronomy: The Simplicity and Superiority of the Bayesian Approach}",
      journal = {\pasa},
         year = 2011,
        month = jun,
       volume = {28},
       number = {2},
        pages = {128-139},
          doi = {10.1071/AS10046},
archivePrefix = {arXiv},
       eprint = {1012.0566},
 primaryClass = {astro-ph.IM},
       adsurl = {https://ui.adsabs.harvard.edu/abs/2011PASA...28..128C}
}

@ARTICLE{2026PASA...43...92D,
       author = {{Duchesne}, S.~W. and {Rose}, K. and {Murphy}, Tara and {Driessen}, Laura N. and {Pritchard}, Joshua and {Moss}, V.~A. and {Galvin}, T.~J. and {Lenc}, E. and {Hotan}, A.~W. and {Ross}, K. and {Thomson}, A.~J.~M. and {Whiting}, Matthew T.},
        title = "{The Rapid ASKAP Continuum Survey (RACS) VIII: Total intensity and circular polarisation images and catalogues at 887.5 MHz from RACS-low2}",
      journal = {\pasa},
         year = 2026,
        month = jul,
       volume = {43},
          eid = {e092},
        pages = {e092},
          doi = {10.1017/pasa.2026.10225},
archivePrefix = {arXiv},
       eprint = {2606.16182},
 primaryClass = {astro-ph.GA},
       adsurl = {https://ui.adsabs.harvard.edu/abs/2026PASA...43...92D}
}

@ARTICLE{2023MNRAS.520.4582P,
       author = {{Posselt}, B. and {Karastergiou}, A. and {Johnston}, S. and {Parthasarathy}, A. and {Oswald}, L.~S. and {Main}, R.~A. and {Basu}, A. and {Keith}, M.~J. and {Song}, X. and {Weltevrede}, P. and {Tiburzi}, C. and {Bailes}, M. and {Buchner}, S. and {Geyer}, M. and {Kramer}, M. and {Spiewak}, R. and {Krishnan}, V. Venkatraman},
        title = "{The Thousand Pulsar Array program on MeerKAT ─ IX. The time-averaged properties of the observed pulsar population}",
      journal = {\mnras},
         year = 2023,
        month = apr,
       volume = {520},
       number = {3},
        pages = {4582-4600},
          doi = {10.1093/mnras/stac3383},
archivePrefix = {arXiv},
       eprint = {2211.11849},
 primaryClass = {astro-ph.HE},
       adsurl = {https://ui.adsabs.harvard.edu/abs/2023MNRAS.520.4582P}
}

@ARTICLE{2026ApJS..284...75B,
       author = {{Boyle}, Andrew W. and {Bouma}, Luke G. and {Mann}, Andrew W.},
        title = "{The TESS All-Sky Rotation Survey: Periods for 1,046,317 Stars within 500 pc}",
      journal = {\apjs},
         year = 2026,
        month = jun,
       volume = {284},
       number = {2},
          eid = {75},
        pages = {75},
          doi = {10.3847/1538-4365/ae6657},
archivePrefix = {arXiv},
       eprint = {2603.05586},
 primaryClass = {astro-ph.SR},
       adsurl = {https://scixplorer.org/abs/2026ApJS..284...75B}
}

@ARTICLE{2026A&A...712A.171R,
       author = {{Ramos-Ceja}, M.~E. and {Lamer}, G. and {Salvato}, M. and {Merloni}, A. and {Sanders}, J.~S. and {Georgakakis}, A. and {Liu}, T. and {Bulbul}, E. and {Buchner}, J. and {Dennerl}, K. and et al.},
        title = "{The SRG/eROSITA All-Sky Survey DR2: Cumulative X-ray catalogues from the first three surveys and multi-wavelength counterparts in the western Galactic hemisphere}",
      journal = {\aap},
         year = 2026,
        month = aug,
       volume = {712},
          eid = {A171},
        pages = {A171},
          doi = {10.1051/0004-6361/202660385},
archivePrefix = {arXiv},
       eprint = {2607.27772},
 primaryClass = {astro-ph.HE},
       adsurl = {https://scixplorer.org/abs/2026A&A...712A.171R}
}

\begin{appendix}
\section{Additional figures}
\label{app:additional_figures}

\begin{figure}[h!]
\centering
\includegraphics[width=0.5\textwidth]{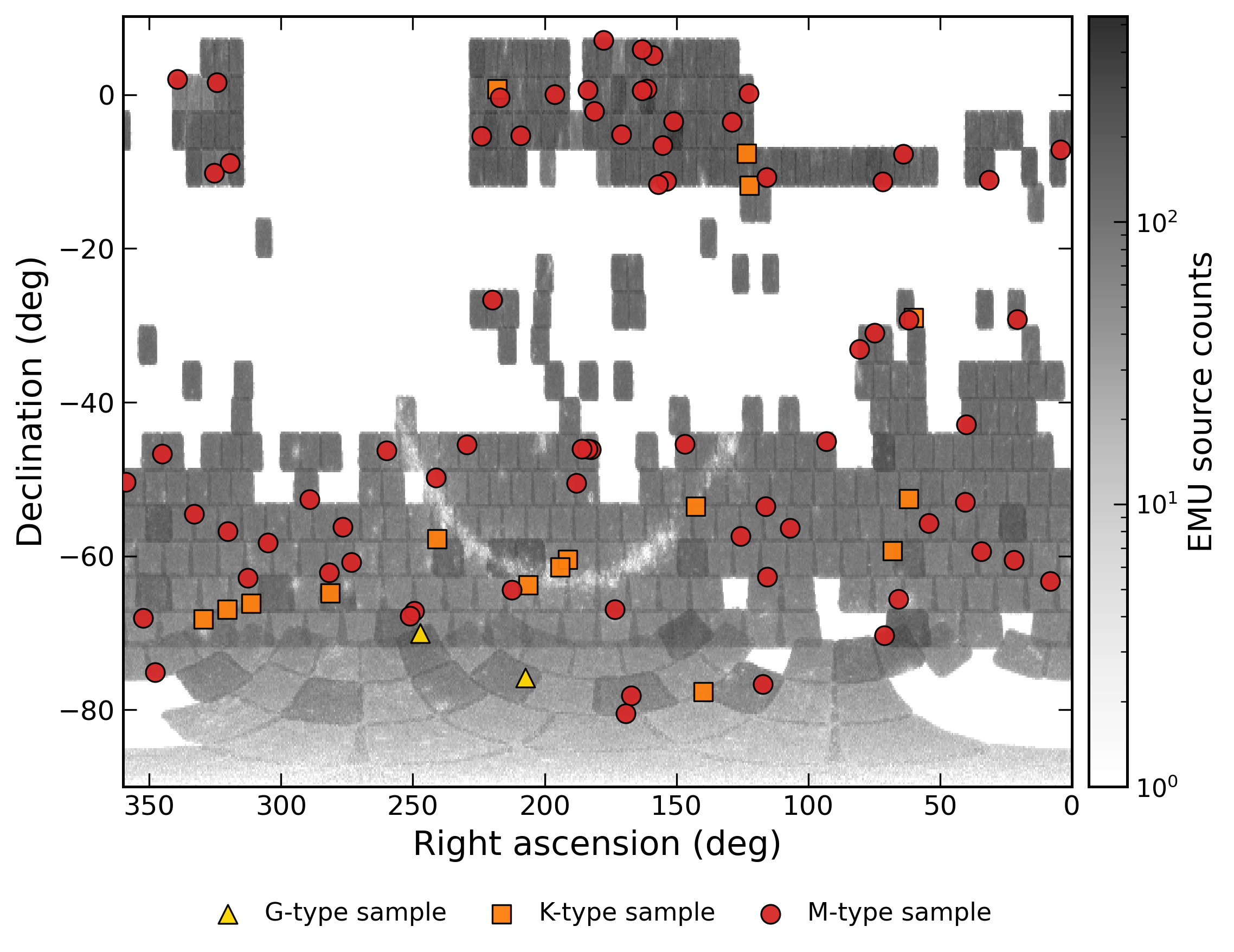}
\caption{Sky distribution of the EMU fields processed in this work and the final G/K/M-type radio sample. The gray-scale background shows the sky distribution of all EMU radio sources in the processed fields, with the colorbar indicating the logarithmically scaled source counts. Filled yellow triangles, orange squares, and red circles denote the selected G-type, K-type, and M-type candidates, respectively.}

\label{figa1}
\end{figure}

\end{appendix}

\end{document}